\documentclass[apj,twocolumn]{openjournal}

\usepackage{booktabs}
\usepackage{amsmath}
\usepackage{array}
\usepackage{svg}
\usepackage{xcolor}
\usepackage{inputenc}

\usepackage{orcidlink}
\usepackage[english]{babel}
\usepackage{setspace}

\usepackage{hyperref}
\hypersetup{
    unicode,
    colorlinks=true,
    linkcolor=linkcolor,
    citecolor=linkcolor,
    filecolor=linkcolor,
    urlcolor=linkcolor,
}

\definecolor{linkcolor}{rgb}{0.0,0.3,0.8}

\newcolumntype{L}[1]{>{\raggedright\let\newline\\\arraybackslash\hspace{0pt}}m{#1}}
\newcolumntype{C}[1]{>{\centering\let\newline\\\arraybackslash\hspace{0pt}}m{#1}}
\newcolumntype{R}[1]{>{\raggedleft\let\newline\\\arraybackslash\hspace{0pt}}m{#1}}

\def \h2{{\rm H_{2}}}

\def \dn4000{D_{{\rm n}}(4000) }

\newcommand\jades{JADES-GS-z6-0}
\newcommand\gn{GNWY-7379420231}
\newcommand\gnshort{GNWY-231}
\newcommand\zenith{Black Pearl}

\begin{document}


\title{
COSMOSPAH: Sequencing Molecular Dust --- \\[1mm]
The Relation between PAHs and the 2175\AA~UV Bump at $\mathbf{z=1}$\\[1mm]
and implications for higher redshifts
\vspace{-15mm}
}

\author{Andreas L. Faisst\orcidlink{0000-0003-3596-8794}$^{1}$}
\noaffiliation

\author{Wuji Wang\orcidlink{0000-0002-7964-6749}$^{1}$}
\noaffiliation

\author{Denis Burgarella\orcidlink{0000-0002-4193-2539}$^{2}$}
\noaffiliation

\author{Andrew Battisti\orcidlink{0000-0003-4569-2285}$^{3,4}$}
\noaffiliation

\author{Darko Donevski\orcidlink{0000-0001-5341-2162}$^{5,6,7}$}
\noaffiliation

\author{Kyle Finner\orcidlink{0000-0002-4462-0709}$^{1}$}
\noaffiliation

\author{Steven Gillman\orcidlink{0000-0001-9885-4589}$^{8,9}$}
\noaffiliation

\author{Carlotta Gruppioni\orcidlink{0000-0002-5836-4056}$^{10}$}
\noaffiliation

\author{Jeyhan S. Kartaltepe\orcidlink{0000-0001-9187-3605}$^{11}$}
\noaffiliation

\author{Marcus N. King\orcidlink{0009-0006-2888-7995}$^{12}$}
\noaffiliation

\author{Thomas Lai\orcidlink{0000-0001-8490-6632}$^{1}$}
\noaffiliation

\author{Lun-Jun Liu\orcidlink{0009-0004-1270-2373}$^{13}$}
\noaffiliation 

\author{Arianna Long\orcidlink{0000-0002-7530-8857}$^{14}$}
\noaffiliation 

\author{Georgios Magdis\orcidlink{0000-0002-4872-2294}$^{8,9,15}$}
\noaffiliation

\author{Ambra Nanni\orcidlink{0000-0001-6652-1069}$^{5,16}$}
\noaffiliation

\author{Huimin Qu\orcidlink{0009-0006-0299-0265}$^{1}$}
\noaffiliation

\author{Alex Rodriguez\orcidlink{0000-0002-8813-9116}$^{1,17}$}
\noaffiliation

\author{Giulia Rodighiero\orcidlink{0000-0002-9415-2296}$^{18,19,20}$}
\noaffiliation


\begin{abstract}

We study the physical connection between the $2175\,{\rm \AA}$ ultraviolet (UV) bump and polycyclic aromatic hydrocarbon (PAH) molecules in a sample of eight $z\approx1$ main-sequence galaxies. To this end, we combine photometric UV bump measurements from various ground-based observatories with JWST/MIRI spectroscopy of 3.3 to $11.3\,{\rm \mu m}$ PAH emission.
We find at $z=1$ that the integrated PAH-to-total infrared luminosity is $\sim2.2$ times larger than the PAH-to-total dust mass.
We find a population-averaged UV bump strength of $0.47\pm0.16$ mag, central wavelength of $2233\pm24$ \AA, and full width at half maximum of $245\pm88$ \AA.
The bump properties depend on specific star formation rate (sSFR); sSFR shows a weak positive correlation with bump central wavelength and a weak to moderate negative correlation with bump width and strength.
We do not identify a statistically significant correlation between PAH emission and UV bump characteristics at fixed sSFR, implying that PAH emission is not a direct observable proxy for the UV bump properties. However, our data are consistent with a systematically steeper dust attenuation curve and red-shifted UV bump in systems with higher PAH fractions.
Assuming C--H molecules to be the main UV bump carriers, we infer the molecular mixture of local to early galaxies. The molecular diversity is similar at $z\approx1-7$, but reduced compared to our Milky Way.
On the other hand, a galaxy at $z=9.33$ shows a distinct molecular mix compared to our $z\approx1$ sample, possibly consistent with different and evolving dust molecule compositions at $z>8$ arising from changes in dust production channels.
These findings emphasize the non-trivial interplay among star formation activity, PAH emission, and UV-absorbing dust, and support a substantial diversity in dust composition that is already in place more than eight billion years ago.\vspace{4mm}
\end{abstract}


\maketitle

\section{Introduction}\label{sec:intro}

Although dust constitutes only a small fraction of the baryon mass of galaxies \citep{Tielens2005}, it exerts a disproportionate influence on their physical conditions and formation and evolution across cosmic time. Yet, many questions remain about how dust properties evolve, particularly in the early Universe, where the limited time available for dust production and processing poses fundamental challenges to understanding its origin.
Dust grains absorb and scatter ultraviolet (UV) and optical radiation and re-emit the absorbed energy at infrared (IR) wavelengths, profoundly shaping our view of galaxies \citep{Salim2020}.
Beyond its observational impact, dust plays a fundamental role in the interstellar medium (ISM), by providing surfaces that catalyze the formation of molecular hydrogen \citep{Grieco2024} and contributing to the thermal balance of the gas \citep{Draine2003,Galliano2018}.
Dust is thus closely linked to star formation and the chemical characteristics of galaxies, therefore understanding its properties and how it changes over time is crucial for deciphering galaxy evolution from the early Universe to the Milky Way and, ultimately, the formation of stellar and planetary systems.

In the Milky Way and nearby galaxies, spatially resolved observations from the UV to the sub-millimeter have advanced our understanding of the dust life cycle by constraining its spatial distribution, mass, temperature, and relation to ISM properties such as metallicity and ionization \citep{Aniano2012,Meixner2013,RemyRuyer2014,Davies2017,Lee2023,Chastenet2019,Chastenet2023,Egorov2025}. In this context, polycyclic aromatic hydrocarbons \citep[PAHs;][]{LegerPuget1984,Allamandola1985,Allamandola1999,Li2020,Tielens2008} provide a valuable probe of small dust molecules and their properties, such as size and charge \citep{Maragkoudakis2020,Draine2021}. PAHs can contribute up to $20\%$ of the total IR luminosity \citep{Smith2007} and up to $15\%$ of the total cosmic carbon mass \citep{Draine2007}. Their mid-IR ($3.3-17\,{\rm \mu m}$) emission has been observed photometrically and spectroscopically throughout the Milky Way and galaxies at low redshifts \citep{ODowd2011,Croiset2016,Sandstrom2023,Whitcomb2024,Whitcomb2026,Murgia2026,Maragkoudakis2018,Maragkoudakis2020}. Due to their brightness, tracing dust molecules through PAHs therefore offers a way to probe the production and destruction of dust --- the intricate dust life cycle --- in both nearby and very early galaxies.

The dust budget of star-forming and quiescent galaxies is regulated by several processes \citep[e.g.,][]{Calura2026,Donevski2026}. Dust is produced by stellar processes, such as supernovae (SNe) on short timescales \citep[$\ll100\,{\rm Myr}$;][]{Kozasa2009} and AGB stars on longer timescales \citep[few $100\,{\rm Myr}$; e.g.,][]{Gail2009,Ferrarotti2006,Nanni2013}, and can be grown in the ISM through the accretion of gas-phase metals \citep[e.g.,][]{Hirashita2013,Zhukovska2016,Calura2026,Toyouchi2026}.
Once injected into the ISM, grains can be destroyed \citep[timescales of few $100\,{\rm Myr}$;][]{Jones2011} or reprocessed by shocks, sputtering, and grain--grain collisions (shattering), while coagulation can modify the grain-size distribution by combining smaller grains into larger aggregates \citep[e.g.,][]{Draine1995,Hirashita2009,Hirashita2009a,Hirashita2013,Tsai1995}. Dust can also be removed through galactic outflows driven by stellar or AGN feedback \citep[e.g.,][]{Ishibashi2015,Lopez2020,Lopez2026}.

\begin{figure*}[t!]
\centering
\includegraphics[angle=0,width=\textwidth]{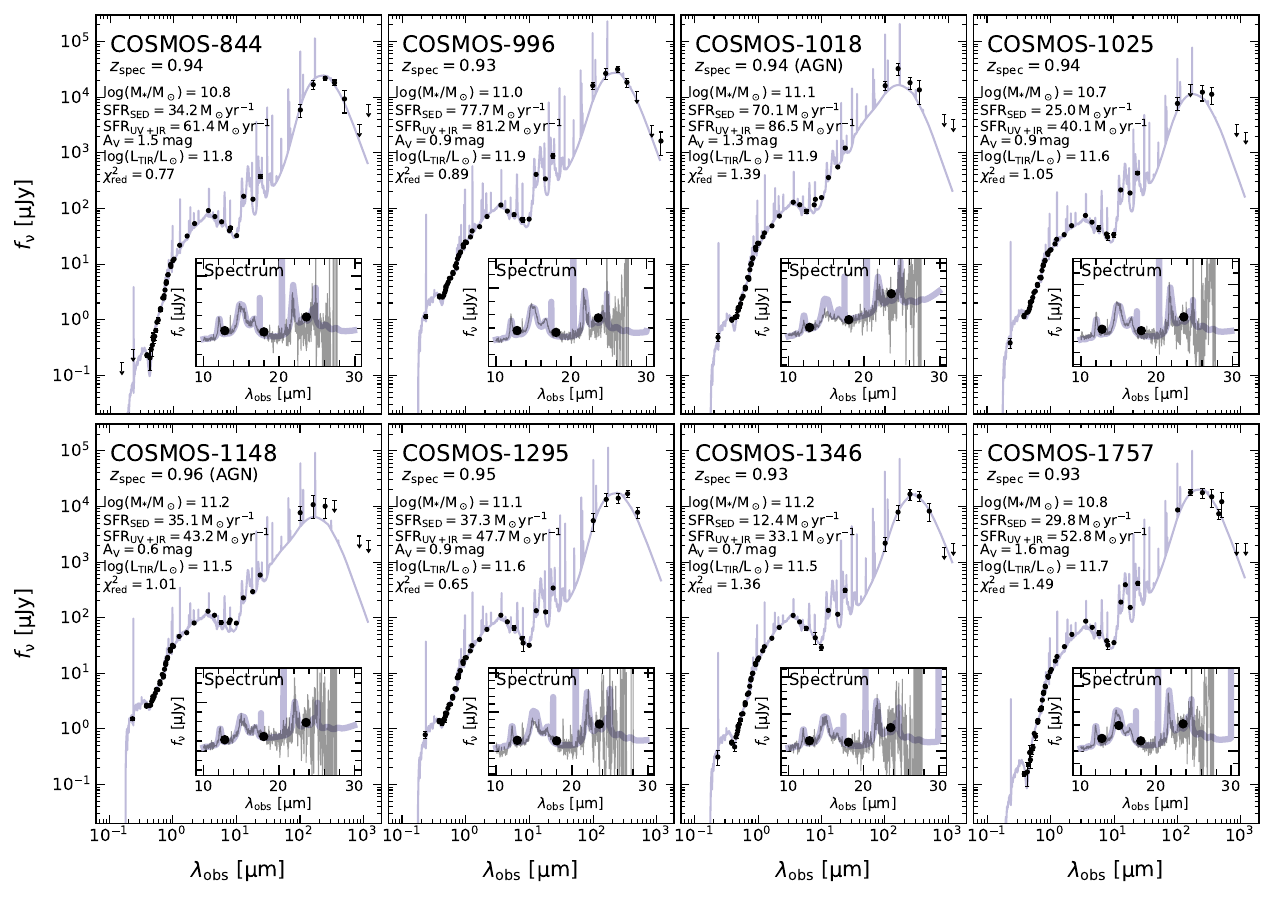}\vspace{-1mm}
\caption{Best-fit SEDs (blue) obtained by \texttt{CIGALE} with input priors listed in Table~\ref{tab:cigale}. The data are shown in black with $3\sigma$ upper limits indicated by black downward arrows. Several measured physical properties are indicated in each panel. The insets show the MIRI/MRS spectrum (gray) overlaid on the best fit and observed data points. The spectrum is not normalized, showing the ability of \texttt{CIGALE} to reproduce the observed PAH spectrum. Note that the strong mid-IR high-ionization emission lines are not well constrained by the photometry only.
\label{fig:seds}}
\end{figure*}

Turning to the UV, the $2175\,{\rm \AA}$ bump (hereafter {\em UV bump}) is a prominent feature of dust extinction and attenuation curves. It is ubiquitous in the extinction curves of the Milky Way \citep[e.g.,][]{Stecher1965,Fitzpatrick2007}, has been observed in nearby galaxies \citep{Battisti2025}, including the Large and Small Magellanic Clouds and M31 \citep{Gordon2003,Bianchi1996,Gordon2024}, and has been identified at higher redshifts mainly through stacking of galaxy spectra \citep{Noll2009,Conroy2010a,Buat2013,Kriek2013,Scoville2015,Battisti2020,Barisic2020,Kashino2021,Zhou2023,Markov2023,Markov2025}. Its strength, however, varies substantially between galaxies and individual sight lines; for example, it is only weakly seen in the Small Magellanic Cloud \citep{Gordon2003}, indicating dependencies on other ISM properties such as metallicity, star formation, and grain properties \citep[e.g., see also review by][]{Salim2020}. The physical origin of the UV bump remains under debate, but it is generally attributed to small carbonaceous grains containing aromatic, $sp^2$-bonded carbon, with PAH molecules and graphitic material among the leading candidate carriers \citep{Leene1987,Bradley2005,Steglich2010,Draine2011,Ma2020,Lin2023}.

\begin{table*}[t!]
\centering
\caption{Physical Properties Derived from the \texttt{CIGALE} SED Fitting.\label{tab:cigalemeasurements}}
\tabletypesize{\scriptsize}
\begin{tabular}{ccccccccc}
\multicolumn{9}{c}{\textbf{(a) Stellar-population and dust properties}}\\[3mm]
\toprule
ID & $M_\star$ & $\mathrm{SFR}_{\rm SED}$ & $\mathrm{SFR}_{10\,\mathrm{Myr}}$ & $\mathrm{SFR}_{100\,\mathrm{Myr}}$ & Age & $M_{\rm dust}$ & $q_{\rm PAH}$ & $E(B-V)$ \\
 & ($10^{10}\,M_\odot$) & $(M_\odot\,\mathrm{yr}^{-1})$ & $(M_\odot\,\mathrm{yr}^{-1})$ & $(M_\odot\,\mathrm{yr}^{-1})$ & (Gyr) & ($10^8\,M_\odot$) & (\%) & (mag) \\
\midrule
844  & $6.5 \pm 0.3$  & $34.2 \pm 1.7$  & $35.4 \pm 1.8$ & $51.7 \pm 2.6$ & $0.5 \pm 0.0$ & $7.7 \pm 0.4$  & $2.01 \pm 0.07$ & $0.50 \pm 0.00$ \\
996  & $10.0 \pm 1.2$ & $77.7 \pm 3.9$  & $77.7 \pm 3.9$ & $77.1 \pm 3.9$ & $3.6 \pm 0.6$ & $7.5 \pm 3.1$  & $3.50 \pm 0.04$ & $0.30 \pm 0.00$ \\
1018 & $13.2 \pm 2.6$ & $70.1 \pm 3.5$  & $70.9 \pm 3.5$ & $79.5 \pm 9.9$ & $1.7 \pm 1.0$ & $3.3 \pm 2.9$  & $1.27 \pm 0.43$ & $0.42 \pm 0.04$ \\
1025 & $4.7 \pm 0.3$  & $25.0 \pm 1.9$  & $25.9 \pm 1.8$ & $37.5 \pm 1.9$ & $0.5 \pm 0.1$ & $2.5 \pm 2.3$  & $3.50 \pm 0.03$ & $0.30 \pm 0.00$ \\
1148 & $14.9 \pm 4.2$ & $35.1 \pm 8.8$  & $35.3 \pm 8.9$ & $37.5 \pm 9.5$ & $2.5 \pm 0.9$ & $2.9 \pm 4.9$  & $3.06 \pm 0.44$ & $0.21 \pm 0.02$ \\
1295 & $12.1 \pm 0.6$ & $37.3 \pm 2.1$  & $37.4 \pm 2.1$ & $38.7 \pm 1.9$ & $2.9 \pm 0.3$ & $6.1 \pm 2.9$  & $2.36 \pm 0.23$ & $0.30 \pm 0.00$ \\
1346 & $15.0 \pm 0.8$ & $12.4 \pm 7.0$  & $12.5 \pm 7.0$ & $13.2 \pm 7.1$ & $3.3 \pm 0.5$ & $12.4 \pm 5.9$ & $5.73 \pm 1.86$ & $0.23 \pm 0.05$ \\
1757 & $5.7 \pm 0.3$  & $29.8 \pm 1.5$  & $30.9 \pm 1.5$ & $45.0 \pm 2.3$ & $0.5 \pm 0.0$ & $4.6 \pm 2.1$  & $2.51 \pm 0.08$ & $0.50 \pm 0.00$ \\
\bottomrule
\end{tabular}

\vspace{4pt}
\begin{tabular}{cccccc}
\multicolumn{6}{c}{\textbf{(b) UV and infrared properties}}\\[3mm]
\toprule
ID & $\log(L_{\rm TIR}/L_\odot)$ & $\mathrm{SFR}_{\rm IR}$ & $\mathrm{SFR}_{\rm UV}$ & $\mathrm{SFR}_{\rm UV+IR}$ & sSFR \\
 & & $(M_\odot\,\mathrm{yr}^{-1})$ & $(M_\odot\,\mathrm{yr}^{-1})$ & $(M_\odot\,\mathrm{yr}^{-1})$ & (Gyr$^{-1}$) \\
\midrule
844  & $11.8 \pm 0.0$ & $60.8 \pm 3.0$  & $0.6 \pm 0.0$ & $61.4 \pm 3.0$ & $0.95 \pm 0.07$ \\
996  & $11.9 \pm 0.0$ & $74.9 \pm 3.7$  & $6.3 \pm 0.3$ & $81.2 \pm 3.8$ & $0.81 \pm 0.11$ \\
1018 & $11.9 \pm 0.0$ & $84.1 \pm 4.2$  & $2.4 \pm 0.1$ & $86.5 \pm 4.2$ & $0.65 \pm 0.15$ \\
1025 & $11.6 \pm 0.0$ & $37.1 \pm 2.8$  & $3.0 \pm 0.2$ & $40.1 \pm 2.8$ & $0.85 \pm 0.06$ \\
1148 & $11.5 \pm 0.1$ & $35.8 \pm 9.0$  & $7.4 \pm 1.9$ & $43.2 \pm 9.2$ & $0.29 \pm 0.11$ \\
1295 & $11.6 \pm 0.0$ & $44.5 \pm 2.5$  & $3.2 \pm 0.2$ & $47.7 \pm 2.5$ & $0.40 \pm 0.03$ \\
1346 & $11.5 \pm 0.2$ & $31.2 \pm 17.5$ & $1.9 \pm 1.1$ & $33.1 \pm 17.6$ & $0.22 \pm 0.12$ \\
1757 & $11.7 \pm 0.0$ & $52.3 \pm 2.6$  & $0.5 \pm 0.0$ & $52.8 \pm 2.6$ & $0.93 \pm 0.07$ \\
\bottomrule
\end{tabular}
\tablecomments{
{\em(a)} lists quantities inferred directly from the \texttt{CIGALE} fitting.
{\em (b)} lists quantities computed from the best-fit SED directly.
The total star-formation rate is calculated as $\mathrm{SFR}_{\rm UV+IR}=\mathrm{SFR}_{\rm UV}+\mathrm{SFR}_{\rm IR}$. The specific star-formation rate is $\mathrm{sSFR}=\mathrm{SFR}_{\rm UV+IR}/\mathrm{M}_\star$, in Gyr$^{-1}$. $\rm L_{\rm TIR}$ is the total infrared luminosity integrated over $8-1000\,{\rm \mu m}$.\\
}
\end{table*}

The connection between the UV~bump, PAHs, and the overall dust properties of galaxies has gained renewed interest following the launch of the {\em James Webb Space Telescope} \citep[JWST;][]{Gardner2023,Rigby2023}. These data suggested from the outset that galaxies in the early Universe ($z>5$) are significantly more UV luminous and massive \citep[e.g.,][]{Casey2024,Xiao2024,Labbe2023,Chworowsky2024}, and that they are also more strongly enriched in metals \citep[e.g.,][]{Nakajima2023,Curti2024,Faisst2026,Stanton2026,Sarkar2025,Scholtz2025,Rodighiero2026} and dust \citep[e.g.,][]{Inami2022,Fudamoto2021,Faisst2026b} than expected.
These galaxies therefore must assemble their stellar mass and heavy-element and dust content on timescales of only a few hundred Myr, raising fundamental questions about the origin, production efficiency, and early evolution of dust in high-redshift galaxies.
Most notably, several galaxies during the Epoch of Reionization \citep[EoR, $z\gtrsim6$;][]{Robertson2013} have now been reported to exhibit pronounced UV bumps \citep{Witstok2023,Ormerod2025,Nanni2025,Fisher2025,Markov2025,Rodighiero2026b}. This suggests chemically evolved ISM conditions and comparatively mature dust grain populations. Understanding the origin of the UV bump and its connection to dust grain properties is therefore key to constraining the formation and evolution of dust in early galaxies.

While detailed studies (which were mostly inconclusive) of the correlation between the UV bump and PAHs have so far been limited to the local Universe \citep[e.g.,][]{Decleir2019,Belles2023,Battisti2025,Massa2022}, JWST now enables such studies in the more extreme environments of earlier galaxies through measurements of PAH species from photometry \citep{Shivaei2022,Shivaei2024,Arriscado2026} and spectroscopy \citep{wang2026,Donnan2026,lofaro2026pahspecs:-043,Sajina2025,McKinney2026,Young2023} out to cosmic noon and beyond \citep{Spilker2023,Wang2026b}.

The goal of this paper is to understand better the connection between UV bump, PAHs, and star formation properties in galaxies close to cosmic noon.
To this end, we combine, for the first time, detailed spectroscopic PAH measurements with photometric measurements of the UV bump in typical $z\approx1$ main-sequence galaxies to investigate the correlation between these quantities and how they relate to other global galaxy properties. The paper is organized as follows. In Section~\ref{sec:datasample}, we present the photometric and spectroscopic data for our sample. In Section~\ref{sec:measurements}, we describe the spectral energy distribution (SED) fitting and UV bump measurements. We present our results in Section~\ref{sec:results} and discuss their implications in Section~\ref{sec:conclusions}.

Throughout this work, we assume a $\Lambda$CDM cosmology with $H_0 = 70\,{\rm km\,s^{-1}\,Mpc^{-1}}$, $\Omega_\Lambda = 0.7$, and $\Omega_{\rm m} = 0.3$. Magnitudes are given in the AB system \citep{Oke1974}. We use a Chabrier initial mass function \citep[IMF;][]{Chabrier2003} calibration to estimate stellar masses and SFRs.

\section{Sample \& Data}\label{sec:datasample}


We focus on a sample of $8$ typical main-sequence galaxies at $z\approx1$ with spectroscopic measurements of all PAH emission bands at $3.3-11.3\,{\rm \mu m}$ from COSMOSPAH, a JWST/MIRI MRS Cycle 3 program \citep[GO-4761; PI: Faisst;][]{wang2026}.
The galaxies are introduced and the reduction of the MIRI/MRS data is discussed in \citet{wang2026}. Here we give a brief overview.

The galaxies all reside in the COSMOS field \citep{Scoville2007,Koekemoer2007}, have been selected to be on the main sequence at $z\approx1$, and span stellar masses of $\rm \log(M/M_\odot)~\approx~10.5 - 11.5$. The sample consists of two visually identified mergers as well as two AGN (COSMOS-1148 is X-ray detected and COSMOS-1018 is identified as AGN by its hot mid-IR dust emission).
Furthermore, the galaxies have been chosen to be face-on to mitigate biases from sight line projections and to facilitate kpc-resolved spatial observations of the disks \citep[e.g.,][]{Battisti2017,Barisic2020}.

\begin{figure}[t!]
\centering
\includegraphics[angle=0,width=0.5\textwidth]{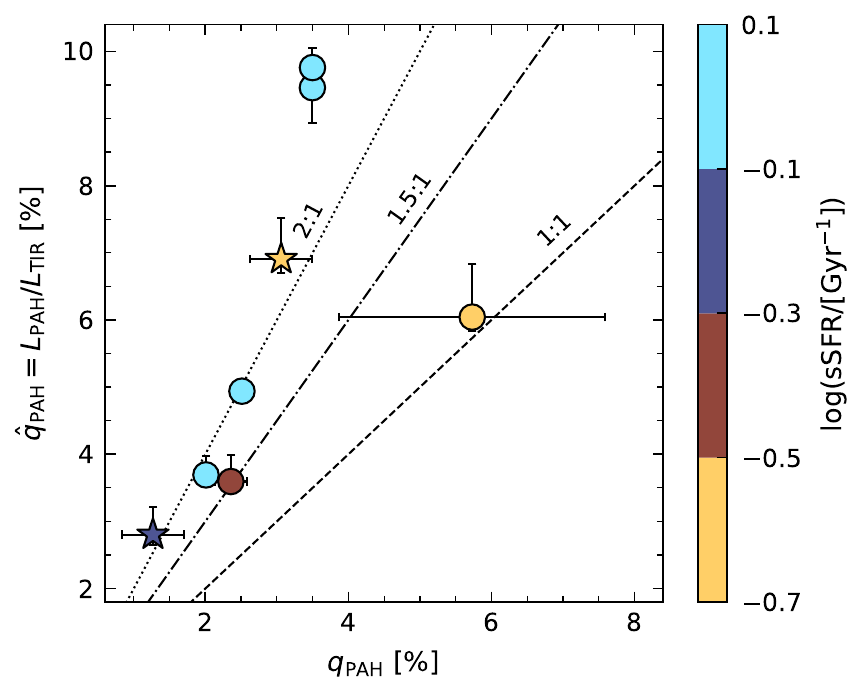}\vspace{-1mm}
\caption{Comparison between the PAH luminosity fraction ($\hat{q}_{\rm PAH} \equiv L_{\rm PAH}/L_{\rm TIR}$) and the PAH mass fraction ($q_{\rm PAH} = M_{\rm PAH}/M_{\rm dust}$). Different relations between these quantities are indicated by the diagonal lines. We find that $\hat{q}_{\rm PAH} \approx 2.2\times q_{\rm PAH}$, although COSMOS-1346, the galaxy with the lowest sSFR, is an outlier. This may be indicative of a dependence of this correlation with star formation density.
\label{fig:qpah}}
\end{figure}

At $z\approx1$, MIRI covers the key PAH bands (3.3, 6.2, 7.7, 8.3, 8.6, and $11.3\,{\rm \mu m}$). We reduced the data with the JWST pipeline v1.19.1 using the reference file \texttt{jwst\_1410.pmap}. Parallel F1000W, F1280W, F1500W, and F1800W imaging provides added constraints on the mid-IR SED and silicate absorption. PAH fluxes are measured with \texttt{CAFE} \citep{Marshall2007,DiazSantos2025}, with uncertainties from end-to-end Monte Carlo sampling that includes MIRI cube variances \citep{wang2026}.

Additionally, the galaxies benefit from a wealth of ancillary data from ground and space observatories \citep{Weaver2022,Shuntov2025}.
Importantly, these data include UV photometry from GALEX \citep{Zamojski2007}, $u$-band data from CFHT \citep{Sawicki2019}, optical data from the Subaru Hyper Suprime-Cam \citep[HSC;][]{Tanaka2017,Aihara2022}, various optical narrow band photometry from the Subaru Suprime-Cam \citep{Taniguchi2007,Taniguchi2015}, VISTA \citep{McCracken2012}, Hubble Space Telescope \citep{Koekemoer2007}, JWST/NIRCam and MIRI \citep[COSMOS-Web;][]{Casey2023}, and Spitzer \citep{Steinhardt2014,Euclid_Partland_2025,Euclid_Moneti_2022}, covering the rest-frame UV and near-infrared of the sources.
Specifically, the GALEX and Subaru photometry is crucial to measure the UV bump as described below.
The sources are also matched to the ``Super-Deblended'' infrared catalog by \citet{Jin2018}, providing Spitzer, Herschel, and JCMT photometry at $24-850\,{\rm \mu m}$.
Figure~\ref{fig:seds} shows the full photometry of all eight sources.\vspace{15mm}

\begin{table*}[t!]
\centering
\caption{Measurements of the UV bump based on a Drude profile (see Equations~\ref{eq:drude1} and~\ref{eq:drude2}) for our work (left).\\
Literature values used in Figure~\ref{fig:fwhmvslam} are listed on the right.
\label{tab:bumpfit}}
\setlength{\tabcolsep}{4pt}
\begin{tabular}{ccccc@{\hspace{4mm}}c@{\hspace{4mm}}lccc@{\hspace{3mm}}c}
\hline\hline\noalign{\vskip 1.5mm}
\multicolumn{5}{c}{COSMOSPAH (this work)} & & \multicolumn{5}{c}{Literature} \\
\cline{1-5} \cline{7-11}\noalign{\vskip 1.5mm}
ID & $E_{\rm bump}$ & $\lambda_0$ & FWHM & $\gamma$ & & Source / Sample & $\lambda_0$ & FWHM & $\gamma$ & Ref. \\
~ & (mag) & (\AA) & (\AA) & ($\rm \mu m^{-1}$) & & & (\AA) & (\AA) & ($\rm \mu m^{-1}$) & \\
\noalign{\vskip 1.5mm}\hline
\noalign{\vskip 1.5mm}
844 & $0.63^{+0.18}_{-0.13}$ & $2202^{+24}_{-13}$ & $262^{+61}_{-49}$ & $0.54^{+0.11}_{-0.10}$ & & Milky Way & 2175 & 473 & 1.00 & 1 \\
996 & $0.39^{+0.01}_{-0.01}$ & $2258^{+2}_{-2}$ & $202^{+5}_{-5}$ & $0.40^{+0.01}_{-0.01}$ & & LMC & 2176 & 430 & 0.91 & 2 \\
1018 & $0.30^{+0.02}_{-0.02}$ & $2263^{+12}_{-12}$ & $405^{+23}_{-22}$ & $0.79^{+0.04}_{-0.05}$ & & SMC & 2114 & 514 & 1.15 & 2 \\
1025 & $0.29^{+0.01}_{-0.01}$ & $2255^{+9}_{-10}$ & $288^{+18}_{-16}$ & $0.57^{+0.04}_{-0.03}$ & & JADES-GS-z6-0 & 2261 & 256 & 0.50 & 3 \\
1148 & $0.56^{+0.07}_{-0.06}$ & $2225^{+1}_{-1}$ & $93^{+10}_{-9}$ & $0.19^{+0.02}_{-0.02}$ & & Black Pearl & 2132 & 413 & 0.91 & 4 \\
1295 & $0.36^{+0.01}_{-0.01}$ & $2228^{+7}_{-6}$ & $282^{+13}_{-15}$ & $0.57^{+0.02}_{-0.03}$ & & GNWY-7379420231 & 2257 & $250^{\dagger}$ & 0.49 & 5 \\
1346 & $0.75^{+0.04}_{-0.04}$ & $2193^{+5}_{-5}$ & $267^{+8}_{-7}$ & $0.56^{+0.01}_{-0.02}$ & & $z\approx2$ sample & $2175^{\dagger}$ & 202--310 & 0.43--0.66 & 6 \\
1757 & $0.45^{+0.25}_{-0.18}$ & $2242^{+33}_{-13}$ & $158^{+177}_{-34}$ & $0.31^{+0.34}_{-0.06}$ & &  & & & &  \\[2mm]
{\bf Average} & $0.47\pm0.16$ & $2233\pm24$ & $245\pm88$ & $0.49\pm0.17$ & & & & & & \\
\hline
\end{tabular}
\tablecomments{
$^{\dagger}$Parameter fixed in the original fit.
{\bf References:} (1) \citet{Valencic2004}; (2) \citet{Gordon2003}; (3) \citet{Witstok2023}; (4) \citet{Rodighiero2026b}; (5) \citet{Ormerod2025}; (6) \citet{Shivaei2022}.
}
\end{table*}



\section{Measurements}\label{sec:measurements}

\subsection{\texttt{CIGALE} SED Fitting}\label{sec:sedfitting}
We used \texttt{CIGALE} \citep{Boquien2019,Burgarella2025} to obtain the best-fit SEDs of the sources based on all the ground and space-based photometry outlined in Section~\ref{sec:datasample}.
As discussed in \citet{Jin2018}, we applied aperture corrections to all fluxes (except the super-deblended fluxes from Spitzer, Herschel, JCMT, ASTE, and IRAM) and converted the units to $\rm \mu Jy$.
For undetected photometry, we used their $3\sigma$ limits which are properly treated as upper limits by \texttt{CIGALE}.
For fitting at fixed spectroscopic redshifts, we deployed the following modules: \texttt{sfhdelayed}, \texttt{bc03}, \texttt{nebular}, \texttt{dustatt\_calzleit}, \texttt{dl2014}, \texttt{skirtor2016}, \texttt{yang20}, and \texttt{redshifting}\footnote{This module applies IGM absorption and other cosmology-related operations.}, whose input parameters are described in Table~\ref{tab:cigale} in Appendix~\ref{app:cigale}. See also \citet{Boquien2019} for more information on these modules and their respective publication references.
Because we can constrain the PAH emission with the JWST/MIRI bands, we preferred the \citet{Draine2014} models over ``smooth'' modified black body models characterized by dust temperature, mid-IR slope, and emissivity \citep[e.g.,][]{Casey2012}. We used a large range of $\alpha$ (power law slope in relation between dust mass and incident radiation field intensity; ${\rm dU}/{\rm dM_{\rm d}} \propto  U^\alpha$)\footnote{Not to be confused with the mid-IR slope $\alpha$ in \citet{Casey2012}.} and $U_{\rm min}$ (minimum radiation field).
For the modules \texttt{skirtor2016} and \texttt{yang20}, we kept the default values (see Table~\ref{tab:cigale}) due to the lack of constraints on AGN properties and X-ray. However, we let the AGN fraction vary (\texttt{skirtor2016} module) to account for possible hot dust mid-IR emission.

We note that \texttt{CIGALE} also outputs the best-fit PAH mass to total {\em dust mass} fraction, here denoted as $q_{\rm PAH}$.
In addition, we define in the following $\hat{q}_{\rm PAH} = L_{\rm PAH}/L_{\rm TIR}$ as the fraction of PAHs contributing to the total {\em infrared luminosity} as measured in \citet{wang2026} from JWST spectroscopy.
Figure~\ref{fig:qpah} compares the two measurements and shows that on average $\hat{q}_{\rm PAH}\approx 2.2\times q_{\rm PAH}$ for our sample. However, we note that COSMOS-1346, the galaxy with the lowest sSFR, has $\hat{q}_{\rm PAH} \approx q_{\rm PAH}$.
This may be indicative of a dependence between those parameters and star formation density.
Because $\hat{q}_{\rm PAH}$ is a more direct measurement (namely directly derived from spectroscopy and the far-IR continuum) than $q_{\rm PAH}$, we commonly use $\hat{q}_{\rm PAH}$ and only report the latter for a fair comparison to literature studies.

Table~\ref{tab:cigalemeasurements} lists the key physical properties measured by \texttt{CIGALE}.
Figure~\ref{fig:seds} shows the final best fits, with insets zooming in on the PAH emission and the overlaid observed MIRI/MRS spectrum. Note the good agreement between the observed and best-fit PAH band structures; even without spectroscopic inputs, \texttt{CIGALE} recovers the PAH emission reasonably well.

\begin{figure}[t!]
\centering
\includegraphics[angle=0,width=1\columnwidth]{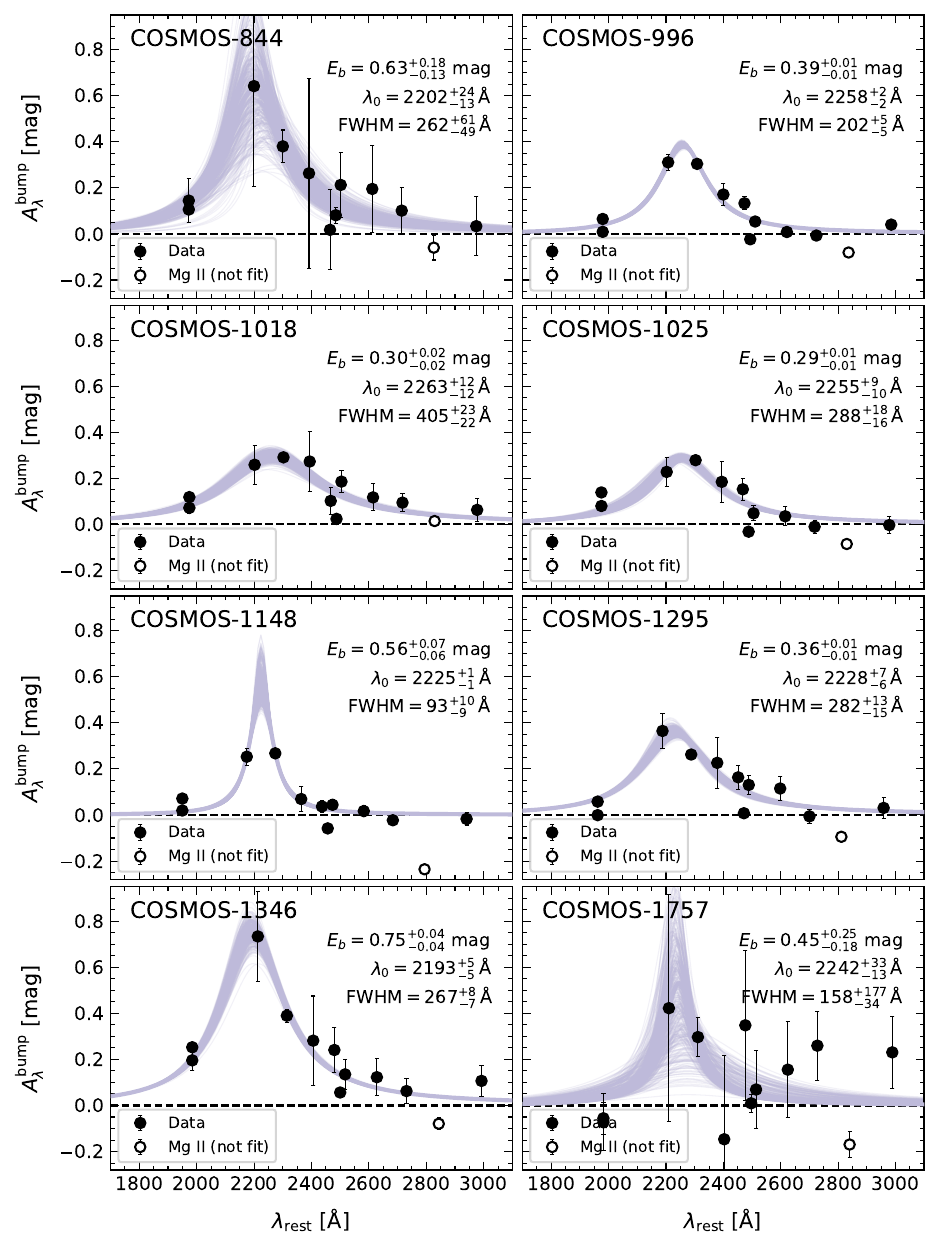}\vspace{-2mm}
\caption{Best-fit bump attenuation curve ($A_{\lambda}^{\rm bump}$, blue) including posterior distribution. The photometry is shown as black circles (note that photometry including \ion{Mg}{2}, empty circle, is not used for fitting). Best-fit values with errors are indicated. COSMOS-1148 is an X-ray-detected AGN and COSMOS-1757 is the faintest galaxy in our sample.
\label{fig:uvbumpfit}}
\end{figure}

\subsection{UV Bump Fitting}\label{sec:bumpfitting}
We used a two-step approach for fitting the UV bump (specifically its attenuation shape, $A_{\rm \lambda}^{\rm bump}$) from the available photometry.

First, we used the {\em Flexible Stellar Population Synthesis} code for Python \citep[FSPS;][]{Conroy2009,Conroy2010} to fit the continuum (excluding the wavelength range $0.18-0.28\,{\rm \mu m}$ around the UV bump) of the galaxies. This approach provides a robust and physically motivated continuum estimate based on all the available photometry, {\em i.e.} the rest-frame UV and optical properties of the galaxies.
We used the \texttt{lmfit} Python package \citep{Newville2014} for fitting FSPS models varying normalization, stellar population age ($1-4\,{\rm Gyr}$), dust attenuation curve slope offset ($\delta_{\rm dust} = -0.5 - 0.5$), and $A_{\rm V}$ ($0-2\,{\rm mag}$). We assumed a constant star-formation history (SFH), solar metallicity, $\log{(U)} = -3$ (ionization parameter), and a \citet{Calzetti2000} dust attenuation curve ({\em i.e.} $\delta=0$ for a Calzetti dust attenuation).
We note that changing these parameters does not have a significant impact on the following results.
An alternative approach would be to fit a power law to photometry around the UV bump. This leads to very similar results, however, we found that this method is less stable in the sense that it depends more on the individual photometry points and their uncertainties compared to a more physically-motivated fit.
Similarly, \texttt{CIGALE} could be used to derive the continuum, however, we found that our method provides a better fit to the limited number of data points around the UV bump.

Following \citet{Shivaei2022}, we then define the bump attenuation via

\begin{equation}
  A_{\lambda}^{\rm bump} =  -2.5 \times \log\left( \frac{f_{\lambda}^{\rm att,tot}}{f_{\lambda}^{\rm att,cont}}\right).
\end{equation}

\noindent At the same time, we define 
\begin{equation}
    A_{\lambda}^{\rm bump} = \kappa_{\rm \lambda,bump} \, {\rm E(B-V)},
\end{equation}

\noindent with E(B--V) the dust attenuation and $\kappa_{\rm \lambda,bump}$ the UV bump reddening curve defined as a Drude profile using the parameterization by \citet{Fitzpatrick2007}

\begin{equation}\label{eq:drude1}
\begin{split}
\kappa_{\rm \lambda,bump} &= c_3 \times D(\lambda,\lambda_0,\gamma) \\
  &= \frac{c_3\,\lambda^{-2}}{\left(\lambda^{-2}-\lambda_0^{-2}\right)^2+\lambda^{-2}\gamma^2},
\end{split}
\end{equation}


\noindent where $c_3$ is a normalization constant and

\begin{equation}\label{eq:drude2}
\gamma = \frac{\mathrm{FWHM}}{\lambda_0^2},
\end{equation}

\noindent where $\lambda_0$ is the central wavelength and FWHM the full width at half maximum of the bump, both in $\rm \AA$.
We define the excess bump strength as

\begin{equation}
\begin{split}
    E_{\rm bump} \equiv {\rm E(B-V)}\,\frac{c_3}{\gamma^2}.
\end{split}
\end{equation}

Note that $\gamma$ is sometimes quoted by models and laboratory experiments and refers to the width of the bump (in $\rm \mu m^{-1}$). 
Because the UV bump strength can depend on the amount of dust attenuation, we define the dimensionless {\it dust-normalized bump strength} similar to \citet{Battisti2025} as

\begin{equation}
\begin{split}
    k_{\rm bump} \equiv \frac{E_{\rm bump}}{{\rm E(B-V)}} = \frac{c_3}{\gamma^2}.
\end{split}
\end{equation}

The uncertainties on all of the UV bump measurements were derived by Monte Carlo sampling of the photometric errors as well as the continuum fit from FSPS.

Table~\ref{tab:bumpfit} lists the UV bump properties for each galaxy. Figure~\ref{fig:uvbumpfit} shows the resulting fits including their posteriors.
Note the ``negative'' attenuation (empty circle) at rest-frame $\approx2800\,{\rm \AA}$, which is caused by \ion{Mg}{2} emission.
Note the strong \ion{Mg}{2} emission in the X-ray detected galaxy COSMOS-1148, supporting its origin as AGN.
This data point was therefore not used in the fit.
Generally, the UV bump is fit well, except for the AGN COSMOS-1148 (the smallest FWHM in the sample) and the faintest galaxy, COSMOS-1757 (largest uncertainties on UV bump measurements). The former has been identified as X-ray AGN \citep[see][]{wang2026}, while the latter is the faintest source in our sample.

\begin{figure}[t!]
\centering
\includegraphics[angle=0,width=0.5\textwidth]{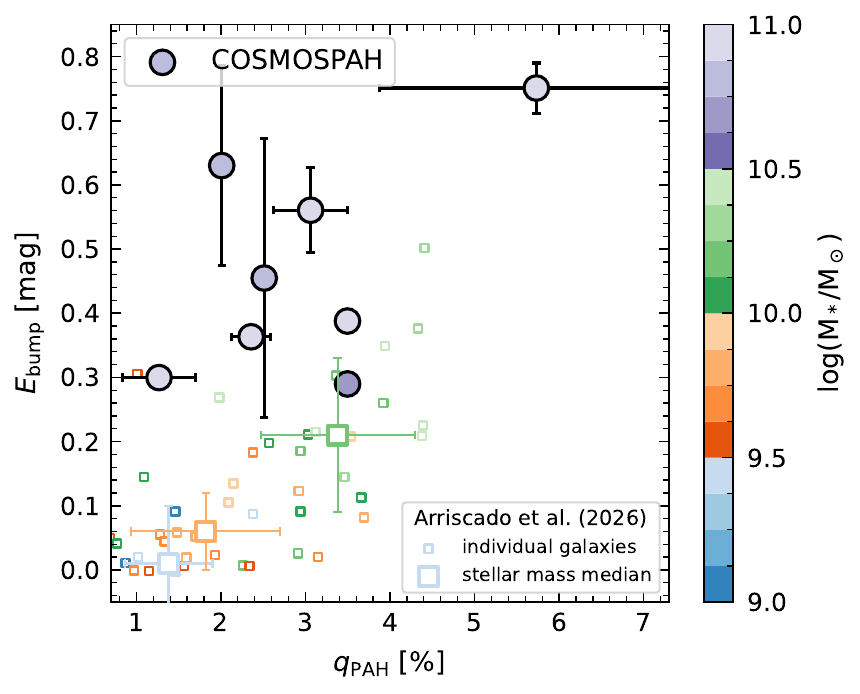}\vspace{-1mm}
\caption{Relation between UV bump strength and PAH mass-to-total fraction, color-coded by stellar mass. AGN are indicated by stars. Our COSMOSPAH $z\approx1$ sample (large symbols) is compared to a recent study by \citet{Arriscado2026} at $z\approx2$, measuring $q_{\rm PAH}$ from photometry and the bump strength from JWST observations (small and large squares showing stacks in stellar mass). The COSMOSPAH sample is generally more massive and exhibits stronger UV bumps at similar PAH mass fractions.
\label{fig:qpahebump}}
\end{figure}

\section{Results}\label{sec:results}

In the following sections, we compare the UV bump measurements to various galaxy properties as well as to the observed PAH emission.

\subsection{UV Bump Properties}\label{sec:bumpproperties}
Figure~\ref{fig:qpahebump} compares the relation between UV bump strength and the PAH mass fraction ($q_{\rm PAH}$) of our COSMOSPAH $z\approx1$ sample to measurements from \citet{Arriscado2026} at $z\approx2$. The latter measure $q_{\rm PAH}$ from photometry and the bump strength from JWST spectroscopy. The symbols are color-coded by stellar mass in four groups. Our sample consists of more massive galaxies and is characterized by stronger UV bumps at similar PAH mass fractions as the literature sample. This is a direct implication of the COSMOSPAH selection function, which is specifically targeting massive, star-forming galaxies to achieve the necessary signal-to-noise ratio in the MIRI IFU observations to measure the PAH emission bands spectroscopically.

\begin{figure}[t!]
\centering
\includegraphics[angle=0,width=0.5\textwidth]{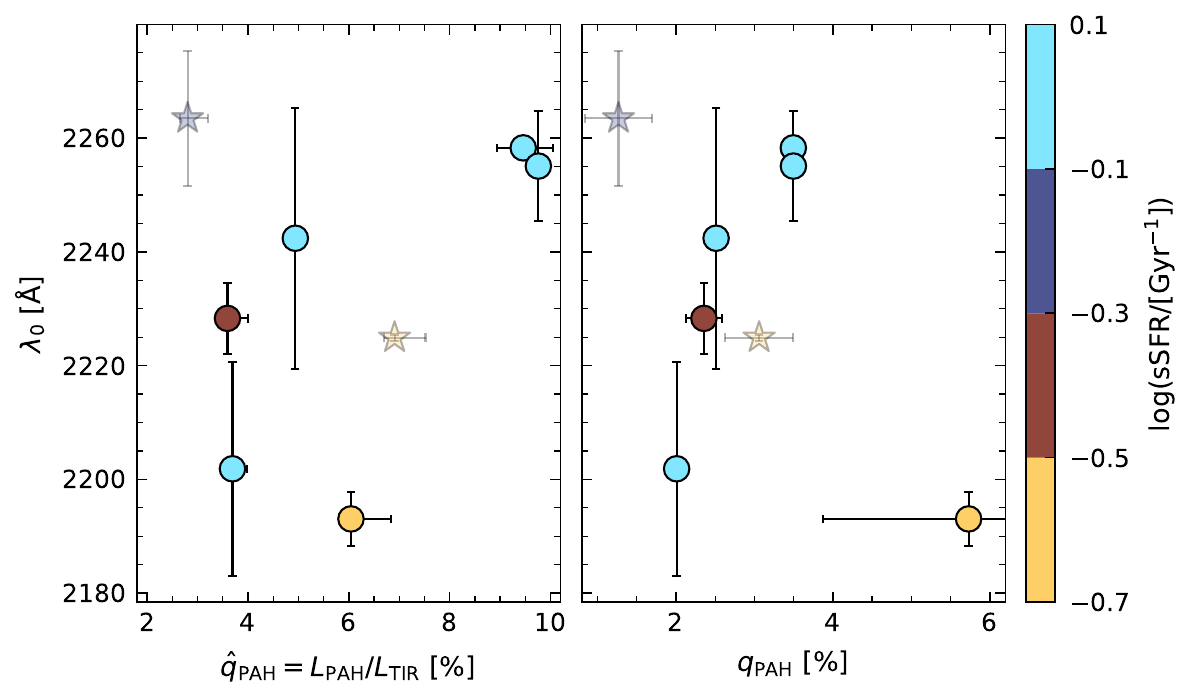}\vspace{-1mm}
\caption{Relation between UV bump central wavelength and PAH luminosity (left) and dust (right) fraction. Symbols are color-coded by sSFR and AGN are indicated by stars.
\label{fig:qpahlambda0}}
\end{figure}

Figure~\ref{fig:qpahlambda0} shows the relation between PAH luminosity and mass fraction and UV bump central wavelength. Especially at fixed sSFR, we find a trend of increasing (redder) $\lambda_0$ with increasing PAH luminosity/mass fraction. Note that we do not consider the AGN here as they may affect the PAH emission. This relation is in agreement with a mixture PAH and ``astrodust'' model in which case an increase in PAH fraction results in a steeper dust attenuation curve (see Section~\ref{sec:bumppah}) due to extending the red wing of the UV bump absorption \citep{Hensley2023,Zhang2025}.

\begin{figure*}[t!]
\centering
\includegraphics[angle=0,width=1\textwidth]{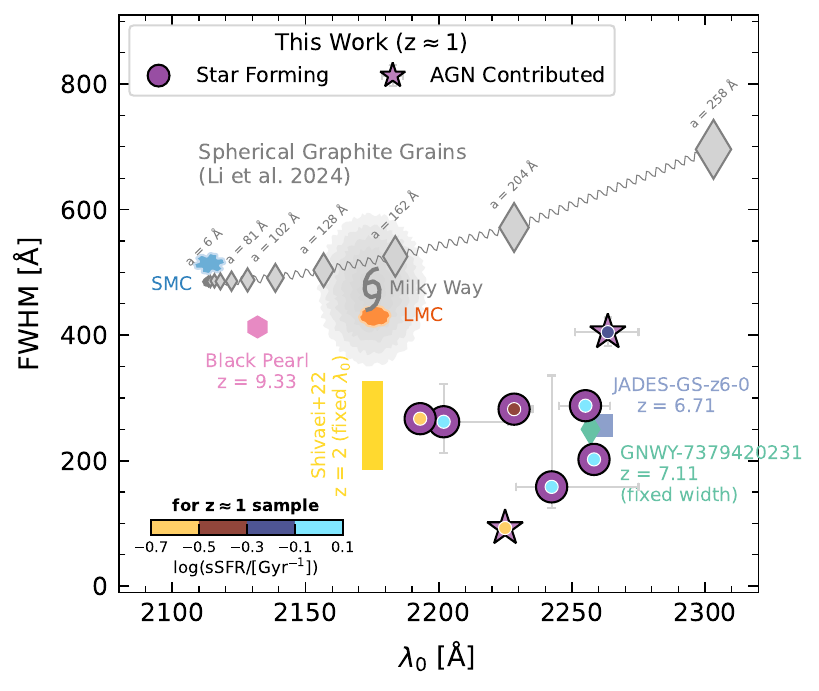}\vspace{-1mm}
\caption{UV bump FWHM versus its central wavelength for our $z\approx1$ measurements (lilac) separated in non-AGN (circles) and AGN (stars). The small dots color-code the sSFR. In addition, we show different measurements from the literature including different Milky Way sightlines \citep[gray cloud;][]{Valencic2004}, the Small (blue cloud) and Large (red cloud) Magellanic Clouds \citep[][]{Gordon2003}, measurements from \citet{Shivaei2022} at $z\approx2$ (at fixed $\lambda_0$, yellow bar), \jades~at $z=6.71$ \citep[blue square;][]{Witstok2023}, \gnshort~at $z=7.11$ \citep[green diamond;][]{Ormerod2025}, and the \zenith~at $z=9.33$ \citep[pink hexagon;][]{Rodighiero2026b}.
The gray diamonds show the model predictions for spherical graphite grains from \citet{Li2024} for increasing grain sizes (left to right).
\label{fig:fwhmvslam}}
\end{figure*}

Figure~\ref{fig:fwhmvslam} shows the UV bump FWHM versus its central wavelength for our sample at $z\approx1$ (lilac circles or stars for AGN, color-coded by sSFR) together with data from the literature (as listed in Table~\ref{tab:bumpfit}). These include measurements from different Milky Way sightlines \citep[gray cloud;][]{Valencic2004}, measurements at $z\approx2$ \citep[at fixed $\lambda_0$, yellow bar;][]{Shivaei2022}, \jades~at $z=6.71$ \citep[blue square;][]{Witstok2023}, \gn~(hereafter \gnshort) at $z=7.11$ \citep[green diamond;][]{Ormerod2025}, and the \zenith~at $z=9.33$ \citep[pink hexagon;][]{Rodighiero2026b}.
In addition, we show the model predictions for spherical graphite grains from \citet{Li2024} for increasing grain sizes (gray diamonds, from left to right increasing in size).
Our measurements at $z\approx1$ agree well with the measurements for \jades~and \gnshort, as well as with the FWHM measured for the $z\approx2$ sample. 
Compared to the Milky Way, we find a smaller bump FWHM and redder $\lambda_0$ for galaxies in our sample.
It is interesting that the galaxy with the lowest sSFR (COSMOS-1346) is also closest to the location of the Milky Way and LMC compared to the other $z\approx1$ galaxies in our sample. We can interpret this as an evolutionary trend; the dust grain compositions evolve from highly star-forming young high-redshift galaxies to less star-forming low-redshift galaxies.
Specifically, larger $\lambda_0$ in early galaxies may be indicative of their overall larger dust grains.
On the other hand, the \zenith~at $z=9.33$ shows a significantly bluer $\lambda_0$ at notably larger FWHM, more comparable to the Milky Way sight lines. 
This may indicate an abrupt change in the dust composition transitioning from $z=9$ to $z=8$. As we show later, the \zenith~could be dominated by smaller dust molecules compared to our sample, \jades, and \gnshort. Such a transition around $z\approx8.5$ has also been noticed in measurements of the dust-to-stellar mass ratio \citep{Bakx2026,Burgarella2025} and is suggested by theoretical models \citep{Osman2026,Osman2026a,Nakazato2026}.
Overall, these results indicate significant differences in the dust grain properties and composition even in early galaxies, and an evolution of the dust composition with sSFR (and thus also with redshift).

The difference between graphite models \citep[gray diamonds;][]{Li2024} and the measurements at $z\approx1$ and higher redshifts suggests that graphite alone (assuming spherical geometry) cannot reproduce the observed bump properties. It would produce a bump FWHM that is too large even for the smallest graphite grains. The UV bump may be caused dominantly by PAH dust molecules, while a contribution from graphite may be expected in local galaxies and our Milky Way.

We note that the two AGN candidates have vastly different (by more than a factor of four) UV bump widths. While the X-ray-detected AGN COSMOS-1148 shows the narrowest bump signature in our sample, COSMOS-1018 (mid-IR identified AGN) shows the most extended UV bump.
This may indicate that the AGN does affect the dust properties or dust compositions in these two galaxies differently, however, larger sample sizes need to be studied for definitive conclusions.

\subsection{Relation between UV Bump and Galaxy Properties}\label{sec:bumpgalaxy}

Next, we investigate the relation between UV bump and integrated physical properties of the galaxies, including stellar mass and star formation. Generally, a connection between these properties is expected if the composition of dust depends on star formation or the age of galaxies \citep[e.g.,][]{Schneider2024}.

\begin{figure}[t!]
\centering
\includegraphics[angle=0,width=1\columnwidth]{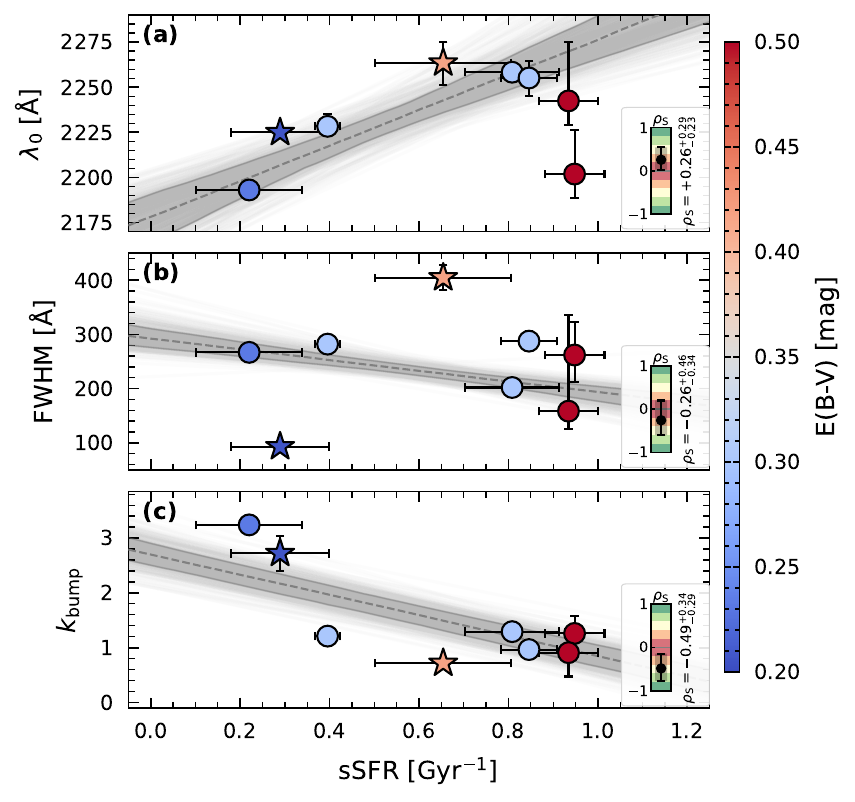}\vspace{-1mm}
\caption{Relation between UV bump central wavelength ($\lambda_0$, panel {\em a}), width (FWHM, panel {\em b}), and dust-normalized strength ($k_{\rm bump}$, panel {\em c}) as a function of specific SFR. The symbols are color-coded by optical stellar attenuation. Linear fits derived from Monte Carlo sampling (thin lines) and their $1\sigma$ posterior range (gray band) are shown. Star symbols mark AGN candidates. The Spearman correlation coefficient ($\rho_s$) including variation obtained through a Monte Carlo sampling is indicated on the bottom right. The bar visualizes the strength of the correlation.
\label{fig:ssfr}}
\end{figure}

Figure~\ref{fig:ssfr} shows the relation between the UV bump FWHM, $\lambda_0$, and dust-normalized bump strength as a function of specific SFR (sSFR). The lines and shaded areas show linear fits (and errors from Monte Carlo sampling) to the data. The symbols are color-coded by optical stellar dust attenuation and the Spearman correlation coefficients ($\rho_s$) are indicated. 
We find a weak positive correlation between $\lambda_0$ and sSFR ($\rho_s = 0.26$) and a weak to moderate negative correlation of bump FWHM and strength with sSFR ($\rho_s = -0.26$ and $-0.49$, respectively). These correlations are weak to moderate but may hint towards a relation between bump properties and star formation density, which has also been suggested in local galaxies \citep{Battisti2025} and at $z\approx2$ \citep{Arriscado2026}.
The positive correlation with $\lambda_0$ may be indicative of larger grains produced in highly star-forming galaxies with young stellar populations, consistent with predictions of the dust grain size distribution from models \citep{Asano2013}. 
However, the physical interpretations may not be that one-sided. For example, although COSMOS-844 and COSMOS-1346 have substantially different sSFRs (in fact the highest and lowest in the sample), they both seem to have the bluest bump central wavelengths. This diversity may reflect different dust formation and processing histories, including the relative contributions of stellar dust production, ISM accretion, and grain fragmentation \citep[see also the analysis by][]{Nanni2025}.
We also mention that we find a correlation between sSFR and stellar optical attenuation E(B-V), hinting towards more dusty star formation in galaxies with higher sSFR. It is noteworthy that the unnormalized bump strength, $E_{\rm bump}$, does not significantly correlate with sSFR due to that reason.

\begin{figure}[t!]
\centering
\includegraphics[angle=0,width=1\columnwidth]{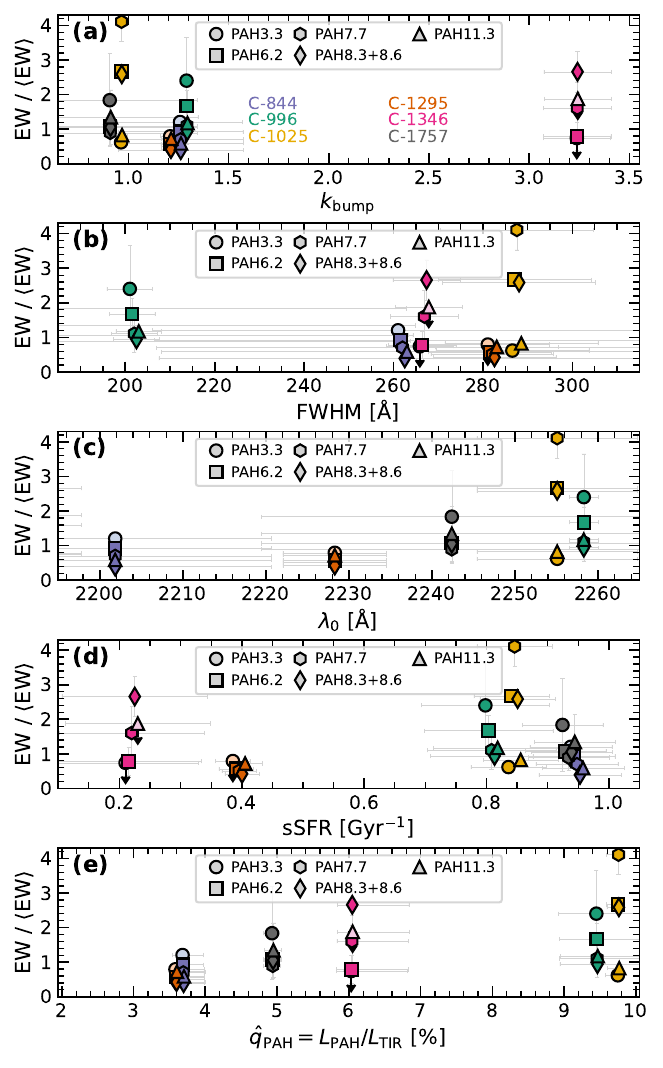}\vspace{-1mm}
\caption{Equivalent widths (EWs) of PAH emission bands as a function of several UV bump characteristics, the sSFR, and PAH fraction. To highlight relative variations, the EWs are normalized by their median value for each PAH species. Upper limits are indicated by downward arrows and paler symbols. Colors distinguish different galaxies, while each PAH band is represented by a unique marker shape. For improved clarity, we applied a small offset in $x$-direction to the measurements of each galaxy.
\label{fig:ew}}
\end{figure}

\subsection{Relation between UV Bump and JWST-measured PAH Emission}\label{sec:bumppah}

\begin{figure*}[t!]
\centering
\includegraphics[angle=0,width=1\textwidth]{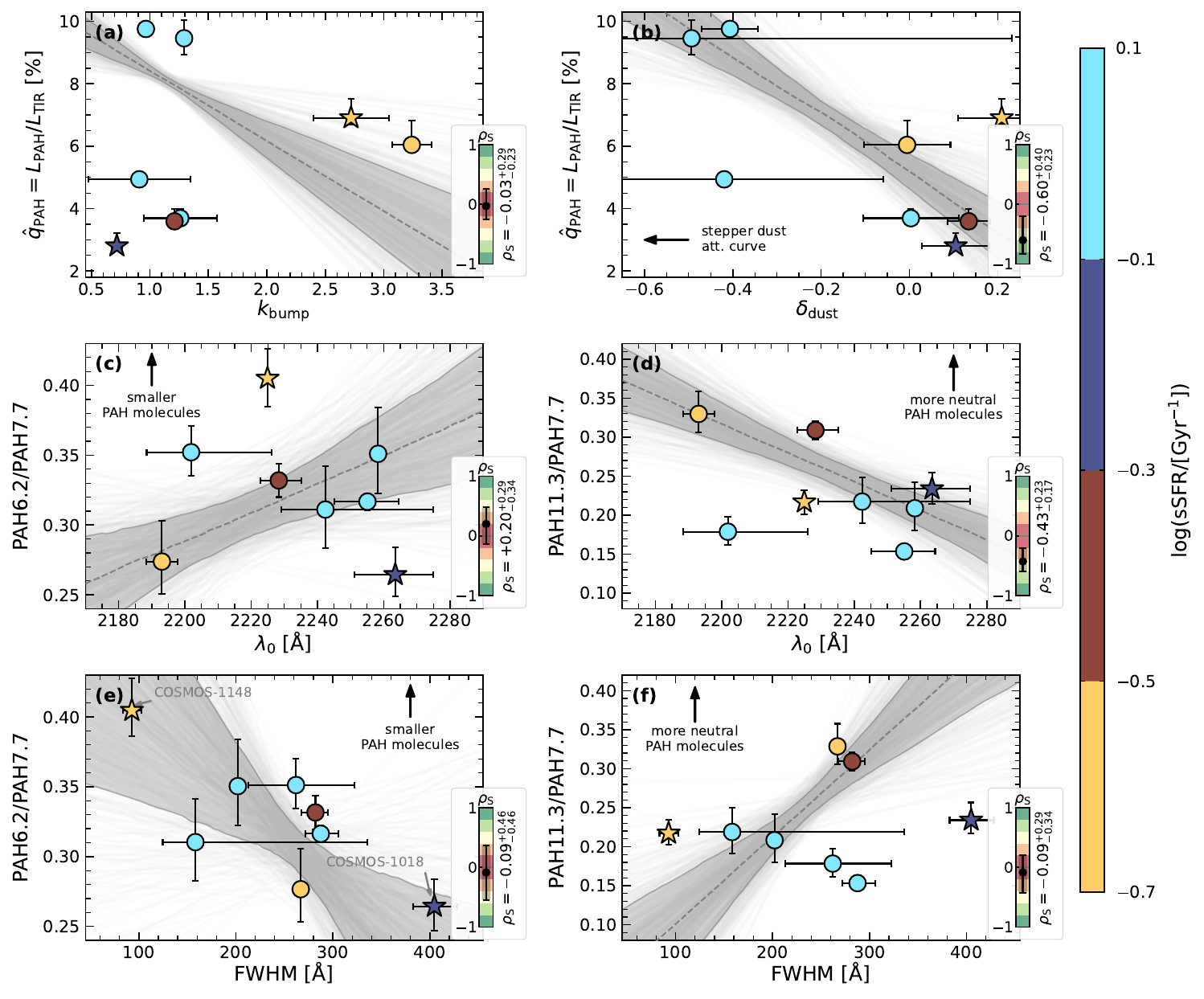}\vspace{-1mm}
\caption{Panels {\em a}--{\em f} show the correlation between PAH properties and UV bump characteristics. The symbols are color-coded by sSFR in four tiers. Stars mark the two AGN, COSMOS-1148 (X-ray detected) and COSMOS-1018 (mid-IR hot dust defined). The linear fits and posterior distributions are shown in gray (note that AGN are not included in the fitting).
The Spearman correlation coefficient ($\rho_s$) including variation obtained through a Monte Carlo sampling is indicated on the bottom right. The bar visualizes the strength of the correlation.
\label{fig:pah}}
\end{figure*}

In this section, we compare JWST-measured PAH properties to the UV bump characteristics.

Figure~\ref{fig:ew} compares the PAH equivalent widths (EWs) to various bump properties, sSFR, and the PAH luminosity fraction.
The PAH EWs were derived from \texttt{CAFE} fitting \citep[see][]{wang2026}; note that most of the PAH $3.3\,{\rm \mu m}$ EWs are upper limits.
For better visual clarity, we normalized the PAH EWs to the median value of each PAH emission band across the galaxy sample.
Each color corresponds to one galaxy and each marker type shows an individual PAH emission band, whereby we combine the $8.3\,{\rm \mu m}$ and $8.6\,{\rm \mu m}$ emissions. For better comparison, we have removed the two AGN, which may have altered PAH emission.

We notice that galaxies with weaker (dust-normalized) UV bump strength show a tendency of having larger PAH EWs (panel {\em a}).
Similarly, galaxies with redder UV bump wavelengths tend to have larger PAH EWs (panel {\em c}). This correlation could be due to the positive correlation between $\lambda_0$ and sSFR (Figure~\ref{fig:ssfr}{\em a}) and PAH EW and sSFR (panel {\em d}, see also \citealt{Lai2020}).
Additionally, galaxies with a higher PAH fraction (per luminosity or mass) tend to have also larger PAH EWs (panel {\em e}). The same is true for the PAH mass fraction, for which holds $\hat{q}_{\rm PAH}\approx 2.2\times q_{\rm PAH}$ (Figure~\ref{fig:qpah}).

The negative trend between PAH EW and dust-normalized bump strength may be at odds with a study at $z\approx2$ by \citet{Shivaei2022}, who find an increasing PAH $8\,{\rm \mu m}$ emission (measured by the $24\,{\rm \mu m}$ photometry divided by SFR) with $\rm E_{bump}$. However, we note that this correlation is likely due to a dependence on stellar mass, while our sample represents a galaxy population at almost fixed stellar mass. Furthermore, their PAH measurements rely on broad band photometry while here we measure the PAH EWs using JWST spectroscopy.

Figures~\ref{fig:pah}{\em a}--{\em f} show various correlations of UV bump characteristics with PAH luminosity fractions and line ratios. The symbols are color-coded in four sSFR tiers, linear fits and Spearman correlation coefficients are shown in each panel similar to Figure~\ref{fig:ssfr}.
In summary, we do not find significant correlations between most of these properties. However, we find a modest negative correlation between PAH fraction vs. dust attenuation curve slope ($\rho_s = -0.60$) and PAH11.3/PAH7.7 vs. bump central wavelength ($\rho_s = -0.43$).
Most of these correlations, except PAH fraction vs. dust attenuation curve slope, are weakened or vanish entirely when fixing the sSFR.

In this context, some galaxies are worth mentioning in detail. 
The two galaxies with the highest $\hat{q}_{\rm PAH}$ and similar sSFR, COSMOS-996 and COSMOS-1025, show a weak UV bump and a steep dust attenuation curve (negative $\delta_{\rm dust}$).
Generally, a steeper dust attenuation curve is associated with {\em overall} smaller dust grains \citep[e.g.,][]{Hou2017,Matsumoto2026,Shivaei2026}. This observation therefore agrees well with the association of a higher fraction of small PAH molecules with a steeper dust attenuation curve.
This is also in agreement with detailed studies of our Milky Way \citep{Zhang2025} and specifically with a mixture model including PAHs and ``astrodust'' as outlined in \citet{Hensley2023} (see also Section~\ref{sec:bumpproperties}).
As a note of caution, $\delta_{\rm dust}$ has also been linked to geometry effects, such as the spatial distribution between star-forming regions and dust \citep[see discussion in][]{Lin2021}. For example, younger stars could be more dust attenuated than older stars, resulting in a differential dust attenuation thus affecting $\delta_{\rm dust}$.
This effect could be related to the star formation properties of galaxies, specifically the sSFR \citep{Reddy2015,Kashino2013}. In fact, we do find that $\delta_{\rm dust}$ correlates with sSFR (higher sSFR resulting in steeper curve; color-coded symbols in Figure~\ref{fig:pah}{\em b}).
However, even in this case, the above finding holds for the highest tier of sSFR.

Star formation impacts the PAH molecule properties \citep[e.g.,][]{Draine2021} such as their sizes (traced by PAH6.2/PAH7.7) and charge (traced by PAH11.3/PAH7.7).
The modest correlations between PAH11.3/PAH7.7 line ratios and bump central wavelength, $\lambda_0$, could therefore be caused by correlations of the latter two quantities with sSFR: in fact, as shown in Figure~\ref{fig:ssfr}{\em a}, higher sSFR correlates weakly with higher $\lambda_0$.
The combined trends could be explained by a negative correlation between PAH11.3/PAH7.7 and sSFR, i.e., more charged PAH molecules with increasing sSFR.
Physically, such a trend is not unexpected due to higher ionizing radiation in environments with higher sSFR.
Unless confirmed by a larger sample, these trends should be interpreted with caution, specifically because of the sparse sampling of sSFR in our sample, which can significantly affect the PAH properties.

So far, we have not considered the two AGN in our sample. In most cases, we find the two AGN at opposite places in the diagrams, suggesting different dust properties among them. For example, the X-ray-detected AGN (COSMOS-1148) shows the highest PAH6.2/PAH7.7 ratio and the shallowest $\delta_{\rm dust}$, indicative of generally smaller PAH molecules \citep[see also][]{wang2026} but overall dominated by large dust grains. 
Most intriguing are the different UV bump widths: $\approx100\,{\rm \AA}$ for COSMOS-1148 (X-ray detected) and $\approx400\,{\rm \AA}$ for COSMOS-1018 (mid-IR defined), while at opposite PAH6.2/PAH7.7 band ratios ($\approx0.40$ for COSMOS-1148 and $\approx0.26$ for COSMOS-1018), but similar PAH11.3/PAH7.7.
These differences could be attributed to different grain properties or secondary dependencies with sSFR and dust attenuation. 
Notably, X-rays may have a strong impact on PAH molecules \citep[e.g.,][]{Donnelly2026}, thus also the bump strength. However, the small sample size makes the interpretation of these results difficult and a further discussion is beyond the scope of this paper.

\subsection{PAH Molecule Sequencing}\label{sec:molecularsequencing}

As shown in Figure~\ref{fig:fwhmvslam}, graphite grains likely play a sub-dominant role in defining the overall properties of the UV bump.
This allows us to carry out a {\em thought experiment}: what is the most representative PAH C--H molecule composition of our $z\approx1$ galaxy sample and how does it compare to galaxies at lower and higher redshifts?
To this end, we use calculations of the absorption central wavelength ($\lambda_0$) and the FWHM of 48 single PAH molecules spanning a large range of carbon atom numbers ($10 < N_{\rm C} < 150$) derived from the quantum-chemical calculations of \citet{Lin2023} and \citet{Lin2025}. While $\lambda_0$ increases approximately linearly with $N_{\rm C}$, the FWHM shows no clear dependence on molecular size. Instead, it is set by the specific C--H configuration of each molecule. See also \citet{Steglich2010} for a similar result obtained by a pure lab-based experiment.

\begin{figure*}[t!]
\centering
\includegraphics[angle=0,width=\textwidth]{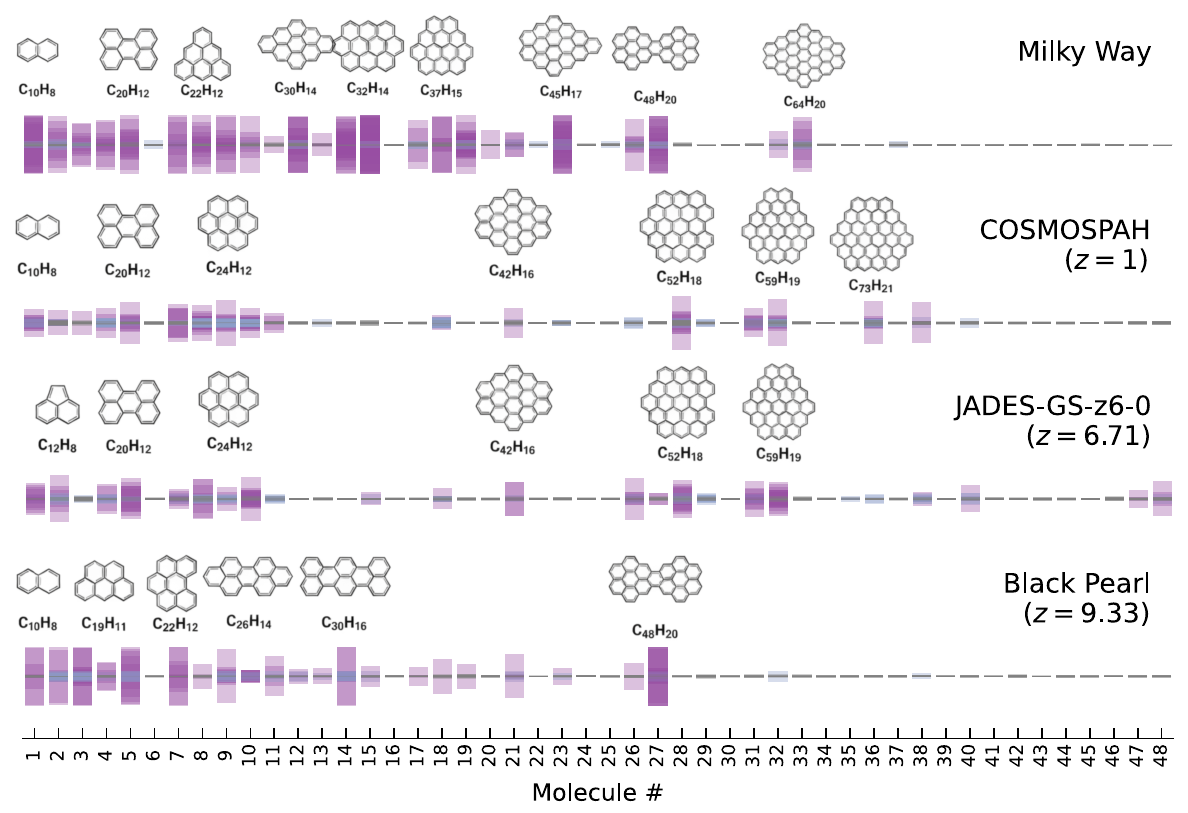}\vspace{-1mm}
\caption{Statistical most probable composition of 48 C--H molecules \citep{Lin2025} derived for the median UV bump FWHM and $\lambda_0$ for the Milky Way (top), the $z\approx1$ sample from this work (second top), \jades~at $z=6.71$ (second bottom), and the \zenith~at $z=9.33$ (bottom). The vertical shades and their darkness correspond to the likelihood of a given molecule species to be part of the molecule composition, obtained by $50$ samples (see Section~\ref{sec:molecularsequencing} and Appendix~\ref{app:sequencing} for more information). The images of the C--H molecules are taken from \citet{Lin2025} and are shown for some of the most abundant predicted molecule species in these galaxies.
\label{fig:molecule}}
\end{figure*}

While \citet{Lin2025} directly fit $A_{\rm \lambda}^{\rm bump}$, we fit the observed combination of UV bump FWHM and $\lambda_0$ to obtain the most likely composition of PAH molecules.
For this, we developed an inverse-modeling approach to derive the distribution of weights for each of the 48 PAH species that matches best the observed FWHM and $\lambda_0$ values. The relative weights were optimized starting from a random seed. An entropy regularization term (common in reinforcement learning) is applied to facilitate a better exploration of the extended parameter space of solutions.
The optimization uses smoothed weighted medians for convergence, while the final solutions were evaluated using the exact weighted medians. Because only two observables constrain the 48 species, the inferred compositions are not unique and should be interpreted as plausible mixtures that are consistent with the measurements rather than as uniquely determined PAH abundances.
We show in Appendix~\ref{app:sequencing} that our method leads to statistically similar results as \citet{Lin2025} and that the solution converges well despite the seemingly degenerate problem (48 independent weights for two observational parameters).

Figure~\ref{fig:molecule} shows the derived molecule distribution for (FWHM,$\lambda_0$) values of our Milky Way, the $z\approx1$ COSMOSPAH sample, \jades~and the \zenith~(see Table~\ref{tab:bumpfit} for the values used).
To first order, we derive very similar molecular compositions for the $z\approx1$ COSMOSPAH sample and \jades~at $z=6.71$. This is consistent with their close location in the FWHM vs. $\lambda_0$ phase space (Figure~\ref{fig:fwhmvslam}).
The molecular composition seems dominated by a mix of smaller molecules, combined with some larger variants, overall covering a large range of carbon atom numbers.
This composition may be different compared to the \zenith~at $z=9.33$, whose UV bump properties can be explained by a molecule mixture that is lacking molecules with larger carbon atom numbers.
The mixture of the Milky Way on the other hand may be explained by a large range of molecules of different sizes.

While this method may not represent the exact molecular mixture in each of these galaxies and galaxy samples, it may hint towards possible interesting relative changes in their most likely molecular compositions across cosmic time. We also note that these measurements relate to the spatially integrated composition and spatially resolved measurements may reveal a larger diversity of molecules.


\section{Discussion \& Conclusions} \label{sec:conclusions}

In this work, we combined JWST/MIRI spectroscopy of individual PAH emission bands with UV bump measurements for eight prototypical main-sequence galaxies at $z\approx1$, providing a new view of how dust molecules, UV bump, and star formation across cosmic time relate to each other.
While the correlation between UV bump and PAH emission has been studied with photometry in the past, JWST/MIRI spectroscopy now enables a more detailed comparison to all PAH emission bands from $3.3$ to $11.3\,{\rm \mu m}$.

The full SED fits of the eight main-sequence galaxies are shown in Figure~\ref{fig:seds} and their corresponding physical parameters are listed in Table~\ref{tab:cigalemeasurements}. The UV bump fits are shown in Figure~\ref{fig:uvbumpfit} with derived properties listed in Table~\ref{tab:bumpfit}. The spectroscopic measurements of the PAH emission bands are presented in the main COSMOSPAH survey paper \citep{wang2026}.\vspace{4mm}

\noindent Our main findings are as follows:\vspace{1mm}

{\bf The UV bump depends on the star-forming environment.}
We measure a mean bump strength of $0.47\pm0.16\,{\rm mag}$, central wavelength of $2233\pm24\,{\rm \AA}$, and FWHM of $245\pm88\,{\rm \AA}$ across the COSMOSPAH $z\approx1$ galaxy sample (Figure~\ref{fig:fwhmvslam}).
These bump properties resemble those measured for the $z\approx7$ galaxies \jades~and \gnshort, but differ from the Milky Way and Magellanic Clouds as well as from the \zenith~galaxy at $z=9.33$. In the latter cases, the bump is more blue-shifted and exhibits a larger FWHM.
Within our sample, we find a weak positive correlation between UV bump central wavelength and sSFR, and a weak to moderate negative trend between the bump width and strength with sSFR (Figure~\ref{fig:ssfr}).
These results suggest that the UV bump properties depend on the star-forming environment, specifically sSFR, in agreement with local studies \citep[e.g.,][]{Battisti2025}; as sSFR evolves across cosmic time for the average galaxy population \citep[e.g.,][]{Davidzon2018,Faisst2016}, it is also expected that the dust properties change --- which motivates the difference in the UV bump properties between our $z\approx1$ sample and the Milky Way and LMC as indicated in Figure~\ref{fig:fwhmvslam}.
Notably, the blue-shifted UV bump in the \zenith~at $z>9$ may indicate yet another different dust composition in the very early universe compared to $z=1-8$.

{\bf PAH emission does not directly predict UV bump properties.}
Despite the detailed PAH measurements enabled by JWST/MIRI, we find little to no correlation with UV bump properties. 
We notice that galaxies with weaker dust-normalized UV bump strength tend to have a spread to larger PAH EWs (Figure~\ref{fig:ew}{\em a}). On the other hand, galaxies with more red-shifted UV bumps tend to scatter towards larger PAH EWs (Figure~\ref{fig:ew}{\em c}). Similarly, galaxies with a higher PAH luminosity fraction tend to reach higher PAH EWs (Figure~\ref{fig:ew}{\em e}).
Other than that, we do not find strong correlations between PAH band ratios and UV bump characteristics after accounting for the dependencies with sSFR (Figure~\ref{fig:pah}).
Instead, sSFR appears to impact PAH properties the most, including their molecular size and ionization state, while also correlating with the UV bump central wavelength. To disentangle these various effects and dependencies, larger samples with a clean selection function and co-spatially resolved PAH, SFR, and UV bump measurements are necessary.
However, we find a more direct connection between the overall PAH fraction and the dust attenuation curve slope (Figure~\ref{fig:pah}{\em b}) at a fixed sSFR (specifically the highest tier): galaxies with higher PAH fractions tend to have steeper attenuation curves, consistent with a dust population containing a larger contribution from small grains.
This effect has also been observed in local studies comparing $q_{\rm PAH}$ with the total-to-selective extinction ratio $R_V$ \citep[e.g.,][]{Zhang2025}. 
Specifically, in this case it is argued that the steepening of the dust attenuation curve is due to PAH growth and the more pronounced red wings of the UV bump \citep[see also][]{Hensley2023}. This is directly compatible with our finding of a redder UV bump wavelength with increasing PAH luminosity/mass fraction (Figure~\ref{fig:qpahlambda0}).

{\bf Molecular sequencing suggests similarities across cosmic time.}
Assuming that the UV bump is dominated by PAH molecules, we can infer statistically plausible molecular mixtures from the observed bump widths and central wavelengths (Figure~\ref{fig:molecule}).
The $z\approx1$ COSMOSPAH sample shows a molecular composition broadly similar to that inferred for \jades~at $z=6.71$, featuring mostly small molecules with some contribution from larger ones. On the other hand, the \zenith~at $z=9.33$ favors a larger contribution from smaller molecules, lacking molecules with larger carbon atom numbers. The Milky Way measurements are consistent with a more diverse mixture of molecular sizes and C--H configurations.
These findings indicate that measurements of the UV bump can, within a statistical framework, be used to constrain relative changes in the molecular dust composition, conditional on the adopted molecular library and the underlying modeling assumptions.
Although the present constraints may only reveal relative changes, they are consistent with the possibility that the molecular composition of dust evolves over cosmic time. In particular, the observed blue-shift of the UV bump central wavelength in the \zenith~may be attributed to a distinct dust molecular population arising from different dust formation channels at very early epochs; for instance, a scenario in which supernovae contribute a larger fraction of the dust budget than stellar mass-loss cycles and ISM grain growth, which are expected to become increasingly important at later times.\vspace{4mm}

In summary, the results presented here point to star formation as an important common influence on the UV bump and PAH emission, rather than a strong direct correspondence between the two.
The correlation between sSFR and UV bump properties suggests that the properties of UV-absorbing dust change with the star-forming environment, while the lack of strong independent correlations with PAH band ratios cautions against using PAH emission as a direct proxy for the UV bump carriers.
Larger samples are needed to disentangle these effects, particularly given the broad range of star formation activity in our sample.
Furthermore, the UV-bump measurements obtained from ground-based photometry, which is characterized by limited spectral sampling, are spatially unresolved. This limitation precludes a direct comparison with spatially resolved PAH emission and tracers of star formation. Spatially resolved UV–optical observations, complemented by JWST spectroscopy of statistically large galaxy samples, will therefore be essential to clarify how the composition, processing history, and spatial distribution of interstellar dust connect UV bump characteristics to specific PAH species and to graphite-dominated dust components.
\vspace{5mm}






\begin{acknowledgments}
{\it Acknowledgments:} 
ALF thanks the organizers of the 2026 Lorentz workshop ``From Dust till Dawn'' and the Lorentz Center for providing an inspiring environment that fostered many discussions which have motivated this manuscript.
DD acknowledges support from the Polish National Agency for Academic Exchange (Bekker grant BPN/BEK/2024/1/00029/DEC/1).
AN acknowledges support from the Narodowe Centrum Nauki (NCN), Poland, through the SONATA BIS grant UMO-2020/38/E/ST9/00077.
CG acknowledges funding from the ASI–INAF agreement 2025–6–HH.0 - PRIMA.
GEM acknowledges the Villum Fonden research grant 13160 ``Gas to stars, stars to dust: tracing star formation across cosmic time,'' grant 37440, ``The Hidden Cosmos,'' and the Cosmic Dawn Center of Excellence funded by the Danish National Research Foundation under the grant No. 140.
This work is based on observations made with the NASA/ESA/CSA \textit{James Webb} Space Telescope. The data were obtained from the Mikulski Archive for Space Telescopes at the Space Telescope Science Institute, which is operated by the Association of Universities for Research in Astronomy, Inc., under NASA contract NAS 5-03127 for JWST.
These observations are associated with programs JWST-GO-01727 and JWST-GO-04761.
Support for some US investigators in program JWST-GO-04761 was provided by NASA through a grant from the Space Telescope Science Institute, which is operated by the Association of Universities for Research in Astronomy, Inc., under NASA contract NAS 5-03127.
Support for some US investigators was provided by NASA through grant JWST-GO-01727.001-A and awarded by the Space Telescope Science Institute, which is operated by the Association of Universities for Research in Astronomy, Inc., under NASA contract NAS 5-26555.
This work made use of \texttt{OverCite} \citep{Shariat2026}, an in-editor citation tool for \LaTeX.
Machine learning tools were used to suggest language improvements within the manuscript.\vspace{3mm}
\end{acknowledgments}

{\em Contributions:} ALF was responsible for the analysis of the data, writing, and submitting the manuscript. WW reduced the JWST data and provided \texttt{CAFE} fits to the PAH emission with the help of TL.
DB supported the fits with \texttt{CIGALE}. 
All authors contributed to this publication by providing feedback on the text and figures.\vspace{3mm}

{\em Facilities:} HST(ACS), JWST, GALEX, Subaru, CFHT, VISTA, Spitzer, Herschel, JCMT\vspace{3mm}

{\em Software:} 
\texttt{astropy} \citep[][]{astropy_2013,astropy_2018,astropy_2022};
\texttt{Jupyter notebook} \citep[][]{Kluyver2016};
\texttt{matplotlib} \citep[][]{Hunter2007};
\texttt{SciPy} \citep[][]{Virtanen2020};
\texttt{NumPy} \citep[][]{Harris2020};
\texttt{CAFE} \citep{Marshall2007,DiazSantos2025};
\texttt{CIGALE} \citep{Boquien2019,Burgarella2025}\vspace{3mm}


\appendix

\setcounter{table}{0}
\renewcommand{\thetable}{A.\arabic{table}}

\section{Input Parameters and Assumptions for \texttt{CIGALE}}\label{app:cigale}

Table~\ref{tab:cigale} lists the input parameter ranges that were assumed to perform SED fitting with \texttt{CIGALE}. Version \textsc{2025.1} of \texttt{CIGALE} was used in this work.

\section{PAH Molecule Sequencing}\label{app:sequencing}

To investigate the possible composition of the PAH population responsible for the observed median FWHM and $\lambda_0$, we use a regularized inverse-modeling approach. We considered a library of 48 PAH molecular species from \citet{Lin2025}, each producing an absorption feature characterized by a FWHM $F_i$ and central wavelength $\lambda_i$.
To start, we assigned each species a non-negative random relative weight $w_i$, normalized such that $\sum_{i=1}^{N}w_i=1$, where $N=48$.

For each trial composition, we calculated the weighted median FWHM and central wavelength independently. Because the ordinary weighted median is not differentiable with respect to the weights, we employed a smoothed approximation during the optimization step. Specifically, for either observable $x_i$, we defined the smoothed cumulative distribution as
\begin{equation}
    G(q)=\sum_{i=1}^{N}w_i
\left[1+\exp\left(-\frac{q-x_i}{T}\right)\right]^{-1},
\end{equation}
and obtained the smoothed median by solving $G(q)=0.5$. We adopted smoothing temperatures (controlling the numerical smoothing) of $T=5\,{\rm \AA}$ for the FWHM and $T=1\,{\rm \AA}$ for $\lambda_0$. We found that this choice of parameters provides the best results, however, the differences to other choices are negligible.
In the following optimization, we evaluated the model medians using the exact weighted-median definition.

We quantified the agreement between the model and observations by a $\chi^2$ analysis with
\begin{equation}
    \chi^2 =
\left(\frac{F_{\rm model}-F_{\rm obs}}{\sigma_F}\right)^2+
\left(\frac{\lambda_{\rm model}-\lambda_{\rm obs}}
{\sigma_\lambda}\right)^2,
\end{equation}
where $F_{\rm obs}$ and $\lambda_{\rm obs}$ are the observed median FWHM and central wavelength, respectively. The $\sigma_F$ and $\sigma_\lambda$ are their associated uncertainties, which we assume to be the range of measured FWHM and $\lambda_0$ for the $z\approx1$ sample and the Milky Way sight lines, and the measurement uncertainties for the single measurement of the \zenith~and \jades.

\begin{figure*}[t!]
\centering
\includegraphics[angle=0,width=0.7\textwidth]{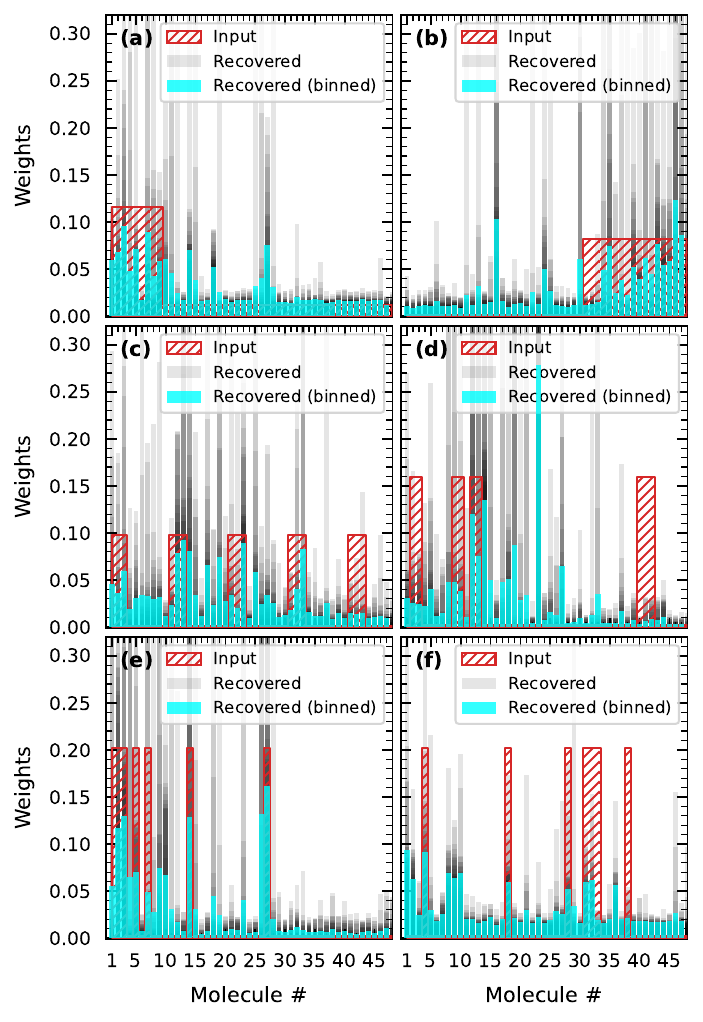}\vspace{-3mm}
\caption{Performance of molecular sequencing algorithm. We assume six input molecule compositions (48 weights, one for each of the 48 C--H molecules), which we then recover using the algorithm described in Appendix~\ref{app:sequencing}. The red histogram shows the input composition, the gray histogram shows the $50$ random repetitions, and the cyan histogram shows the recovered binned composition. Statistically our algorithm is able to recover the input weights of the 48 molecules, thus provides a tool to characterize the molecule composition of galaxies.
\label{fig:simulation}}
\end{figure*}

To account for the degeneracy inherent in inferring 48 weights from only two observables, we introduced an entropy regularization term, $H=-\sum_i w_i\ln w_i$, and minimized the objective function $J=\chi^2-\alpha H$, where $\alpha$ controls the strength of the regularization. This term favors more distributed compositions among solutions with comparable fits to the observations, without imposing additional observational constraints. We found that the results are not very sensitive to $\alpha$ for which we chose $0.01$.

The optimization was performed using the \textsc{l-bfgs-b} algorithm (part of the \texttt{scipy.optimize.minimize} Python package), with the weights parameterized through a \textsc{softmax} transformation to ensure non-negativity and unit normalization. To reduce sensitivity to the initial conditions, we repeated the optimization from 100 independent initial compositions drawn from a Dirichlet distribution. We then recalculated the exact weighted medians for each resulting solution and ranked the solutions by their observational $\chi^2$.
The resulting weights represent candidate relative compositions consistent with the observed feature properties under the adopted model assumptions. Given the limited number of observational constraints, these compositions are not unique, and the entropy regularization should be interpreted as a selection criterion rather than as evidence for a uniquely determined physical PAH abundance distribution.
In addition, we repeat this algorithm $50$ times with different starting random seeds to obtain the final distribution of compositions.

To quantify the performance of the algorithm, we conducted simulations in which we assumed specific input PAH molecule compositions (Figure~\ref{fig:simulation}):
{\em (i)} two compositions with either small or large molecules (panel {\em a} and {\em b}),
{\em (ii)} sequentially picked molecule groups (panel {\em c}),
{\em (iii)} a composition of a small and a large groups (panel {\em d}), 
{\em (iv)} a composition similar to the \zenith~(panel {\em e}), 
{\em (v)} the composition fit by \citet{Lin2025} for \jades~(panel {\em f}). 
The red histogram shows the input composition, the gray histogram shows the $50$ repetitions, and the cyan histogram shows the recovered binned composition.
This experiment shows that we are able to recover the input weights of the 48 molecules statistically. Importantly, we reproduced the results by \citet{Lin2025} for \jades, who only used a subset of the 48 molecules and fit $A_{\lambda}^{\rm bump}$ while we fit directly the (FWHM,$\lambda_0$) combination.
Overall, this algorithm therefore allows us to statistically assess the composition of PAH molecules in galaxies --- assuming these are dominated by PAH C--H molecules and not other dust species.

\begin{deluxetable*}{lll}[b!]
\tabletypesize{\scriptsize}
\tablewidth{0pt}
\tablecaption{Input Parameters Adopted for the \texttt{CIGALE} SED Fitting\label{tab:cigale}}
\tablehead{
\colhead{Module} & \colhead{Parameter} & \colhead{Adopted value(s)}
}
\startdata
\texttt{sfhdelayed} & Main-population $\tau$ (Myr) & 100, 500, 1000, 2000, 9000 \\
 & Main-population age (Myr) & 200, 500, 1000, 1500, 2000, 3000, 4000 \\
 & Burst $\tau$ (Myr) & 50 \\
 & Burst age (Myr) & 20 \\
 & Burst mass fraction & 0 \\
\hline
\texttt{bc03} & Initial mass function & Chabrier \\
 & Stellar metallicity, $Z$ & 0.02 \\
 & Young--old separation age (Myr) & 10 \\
\hline
\texttt{nebular} & Ionization parameter, $\log U$ & $-2.0$ \\
 & Gas metallicity, $Z_{\rm gas}$ & 0.02 \\
 & Electron density (cm$^{-3}$) & 100 \\
 & Lyman-continuum escape fraction & 0 \\
 & Lyman-continuum dust-absorption fraction & 0 \\
 & Line width (km s$^{-1}$) & 300 \\
\hline
\texttt{dustatt\_calzleit} & $E(B-V)_{\rm young}$ & 0.00, 0.25, 0.50, 0.75, 1.00 \\
 & $E(B-V)_{\rm old}/E(B-V)_{\rm young}$ & 1.0 \\
 & UV-bump central wavelength (nm) & 217.5 \\
 & UV-bump FWHM (nm) & 35.0 \\
 & UV-bump amplitude & 0, 1, 2, 3 \\
 & Attenuation-curve slope, $\delta$ & $-0.50$, $-0.17$, 0.17, 0.50 \\
\hline
\texttt{dl2014} & PAH mass fraction, $q_{\rm PAH}$ (\%) & 0.5, 1.0, 1.5, 2.0, 2.5, 3.0, 3.5, 7.0 \\
 & Minimum radiation field, $U_{\min}$ & 0.1, 0.5, 1.0, 5.0, 15.0, 30.0 \\
 & Radiation-field power-law slope, $\alpha$ & 1.0, 1.2, 2.0, 2.5, 3.0 \\
 & PDR dust fraction, $\gamma$ & 0.1 \\
\hline
\texttt{skirtor2016} & Optical depth at $9.7\,\micron$, $\tau_{9.7}$ & 7 \\
 & Radial dust-density exponent & 1.0 \\
 & Polar dust-density exponent & 1.0 \\
 & Torus half-opening angle (deg) & 40 \\
 & Outer-to-inner radius ratio & 20 \\
 & Dust mass fraction in clumps & 0.97 \\
 & Viewing angle (deg) & 30 \\
 & Accretion-disk type & 1 \\
 & Accretion-disk slope modification & 0 \\
 & AGN fraction & 0.0, 0.1, 0.2 \\
 & Polar-dust extinction law & SMC \\
 & Polar-dust $E(B-V)$ & 0.03 \\
 & Polar-dust temperature (K) & 100 \\
 & Polar-dust emissivity index & 1.6 \\
\hline
\texttt{yang20} & X-ray photon index, $\Gamma$ & 1.8 \\
 & High-energy cutoff (keV) & 300 \\
 & $\alpha_{\rm ox}$ & $-1.9$ \\
 & Maximum $\alpha_{\rm ox}$ deviation & 0.2 \\
 & Viewing-angle coefficients $(a_1,a_2)$ & $(0.5,0)$ \\
 & LMXB and HMXB luminosity offsets & 0, 0 \\
\hline
\texttt{redshifting} & Redshift & Fixed to the spectroscopic value \\
\hline
\texttt{pdf\_analysis} & Additional relative flux uncertainty & 0.10 \\
 & Treatment of upper limits & \texttt{noscaling} \\
 & Redshift precision & 3 decimal places \\
 & Mock analysis & Disabled
\enddata
\tablecomments{Only parameters that affect the physical model grid or likelihood calculation are listed. Parameters with multiple values are sampled over all listed grid points; all other parameters are fixed.}
\end{deluxetable*}
\newpage\clearpage


\bibliography{bibli}{}
\bibliographystyle{aasjournalv7}




\newpage
{\footnotesize
\noindent\textbf{Affiliations}
\vspace{4pt}
\begin{list}{}{%
  \setlength{\leftmargin}{1.8em}
  \setlength{\itemindent}{-1.8em}
  \setlength{\itemsep}{2pt}
  \setlength{\parsep}{0pt}
}
\item [1] IPAC, California Institute of Technology, 1200 E. California Blvd., Pasadena, CA 91125, USA
\item [2] Aix Marseille Universit\'e, CNRS, CNES, LAM, Marseille, France
\item [3] International Centre for Radio Astronomy Research, University of Western Australia, 7 Fairway, Crawley, WA 6009, Australia
\item [4] Research School of Astronomy and Astrophysics, Australian National University, Cotter Road, Weston Creek, ACT 2611, Australia
\item [5] National Center for Nuclear Research, Pasteura 7, 02-093 Warsaw, Poland
\item [6] SISSA, Via Bonomea 265, 34136 Trieste, Italy
\item [7] INAF, Osservatorio Astronomico di Trieste, via Tiepolo 11, I-34131, Trieste, Italy
\item [8] Cosmic Dawn Center (DAWN), Copenhagen, Denmark
\item [9] Department for Space Research and Space Technology (DTU Space), Technical University of Denmark, Elektrovej 327, DK-2800 Kgs. Lyngby, Denmark
\item [10] INAF, Osservatorio di Astrofisica e Scienza dello Spazio di Bologna, Via Gobetti 93/3, 40129 Bologna, Italy
\item [11] Laboratory for Multiwavelength Astrophysics, School of Physics and Astronomy, Rochester Institute of Technology, 84 Lomb Memorial Drive, Rochester, NY 14623, USA 
\item [12] California Institute of Technology, 1200 E. California Blvd., Pasadena, CA, 91125 USA 
\item [13] Department of Physics, Washington University in St. Louis, One Brookings Drive, St.
Louis, MO, 63130 USA
\item [14] Department of Astronomy, The University of Washington, Seattle, WA 98195, USA
\item [15] Niels Bohr Institute, University of Copenhagen, Jagtvej 128, DK-2200 Copenhagen, Denmark
\item [16] INAF - Osservatorio Astronomico d’Abruzzo, Via Maggini SNC, 64100, Teramo, Italy
\item [17] Department of Astronomy, University of Michigan, Ann Arbor, MI, USA
\item [18] Dipartimento di Fisica e Astronomia ``G. Galilei'', Universit\`a di Padova, Vicolo dell'Osservatorio 3, 35122 Padova, Italy
\item [19] INAF, Osservatorio Astronomico di Padova, Vicolo dell'Osservatorio 5, 35122 Padova, Italy
\item [20] Centro di Ateneo di Studi e Attivit\`a spaziali ``Giuseppe Colombo'' --- CISAS, via Venezia, 1-35131-Padova, Italy

\end{list}
\vspace{4pt}
}


\end{document}